\pdfoutput=1
\documentclass[11pt]{article}

\usepackage{amsmath}
\usepackage{amssymb}
\usepackage{booktabs}
\usepackage[margin=1in]{geometry}
\usepackage{setspace}
\usepackage{float}
\usepackage{natbib}
\usepackage{graphicx}
\usepackage{authblk}
\usepackage{tikz}

\title{A Comparison of Confidence Interval Estimators for Clone-Censor-Weighted Analyses}

\author[1]{Arman Oganisian}
\author[2]{Richa Joshi}
\author[2,3]{Lexie R. Grove}
\author[3]{Kaleen N. Hayes}

\affil[1]{Department of Biostatistics, Brown University, Providence, RI, USA}
\affil[2]{Center for Gerontology and Healthcare Research, Brown University, Providence, RI, USA}
\affil[3]{Department of Health Services, Policy, and Practice, Brown University, Providence, RI, USA}

\begin{document}

\maketitle

\begin{abstract}
Comparative effectiveness studies are often conducted to estimate effects of treatment initiation on outcome incidence rates. When using observational data, these estimates are prone to measured time-varying confounding. Moreover, patients typically do not initiate the treatments of interest exactly at the index date. Standard regression methods cannot adjust for such confounding, and defining treatment cohorts based on post-index initiation induces immortal time bias. Point estimation of treatment effects using clone-censor-weighting (CCW) can alleviate both issues. However, interval estimation is challenging. CCW analyses often rely on the nonparametric bootstrap, but it 1) can be prohibitively slow, 2) can fail to produce nominal coverage with rare outcomes, and 3) is vulnerable to non-convergence in small samples. Other alternatives based on the Bayesian bootstrap and the empirical sandwich variance have their own drawbacks and advantages. Yet, few formal comparisons of these interval estimators for CCW have been done, and there is little guidance about their relative performance. We address this gap by comparing these methods using simulations across complex settings with rare outcomes and few initiators. We end with a real-world data comparison that uses these methods to estimate effects of loop diuretic initiation strategies on mortality in Medicare claims data.
\end{abstract}

\newpage

\section{Introduction}

Observational studies are often conducted to estimate the effect of initiating versus not initiating some treatment on outcome incidence rates. These studies begin by specifying certain ``eligibility criteria'' that define the target population. Subjects who meet these criteria are identified in an observational database, and follow-up begins at the first time at which each subject meets these criteria---known as time zero. Ideally, at time zero, we would group patients based on who initiates the treatment of interest and who does not. Then, we could compare outcomes at the end of some defined follow-up period while adjusting for pre-time-zero confounders using standard causal methods (e.g., inverse weighting). For example, our analysis in this paper is concerned with estimating the effect of loop diuretics (LDs) on 1-year mortality among nursing home (NH) residents who are on gabapentinoids (the eligibility criteria). Time zero is the first time at which a subject is in a nursing home \textit{and} initiates a gabapentinoid. We could in principle categorize patients as either initiating or not initiating LDs at time zero and then proceed to compare adjusted incidence of mortality after one year across the two groups. Such straightforward analyses essentially view initiation as a point treatment applied at time zero.

A key impediment, however, is that very few patients may initiate treatment exactly at time zero. This motivates a refinement of the point-treatment analysis in which we instead analyze initiation as a \textit{time-varying} treatment and allow a grace period window for this initiation to occur. In the example of our data analysis, two such initiation strategies are ``initiate LDs within 12 weeks of gabapentinoid initiation'' versus ``do not initiate LDs within 12 weeks of gabapentinoid initiation.'' The idea is that a patient who instead initiates, say, at week 3 is still consistent with the former strategy at time zero, despite not initiating exactly at time zero. There are two remaining problems. The first is that the aforementioned patient is actually consistent with \textit{both} strategies up until their initiation at week 3; e.g., in week 2 they are following both strategies. Attributing that event-free person-time differentially to only one of the strategies would still result in immortal time bias \citep{hernan2016specifying}. The second issue is that, since initiation is now a time-varying treatment, effects are prone to confounding by observed time-varying covariates.

The method of clone-censor-weighting (CCW) estimates effects of such grace-period initiation strategies while resolving both issues. In CCW, a subject's person-time that is consistent with both treatment strategies contributes to estimation of average outcomes under both. It is as if we made two ``clones'' of each subject and assigned one to initiate within the grace period and the other to not initiate. The cloning eliminates differential attribution of event-free person-time and the resulting immortal time bias. A clone's person-time that is inconsistent with its assigned strategy is excluded from estimation of average outcomes under that strategy---known as ``artificial censoring.'' In order to adjust for the selection bias induced by this exclusion, the remaining person-time of the clone is inverse-weighted by a time-varying treatment probability model that includes both time-fixed and time-varying confounding. Using these weights, effect estimation is then done through a weighted marginal structural outcome model.

Because CCW involves multiple steps, confidence interval estimation is typically done with the nonparametric bootstrap \citep{efron1979bootstrap} to account for the sampling variability in all stages. The \textit{entire} procedure from cloning to weighted outcome model estimation is repeated across many bootstrap resamples to generate draws from the sampling distribution of the CCW estimator. However, the bootstrap is not ideal for several reasons. First, in small samples, it is common to get pathological resampled data sets in which models that converged on the full data do not converge at all. This leads to an array of ad hoc maneuvers ranging from post hoc model simplification to simply tossing out failed bootstrap replicates. For example, \cite{Young2020CausalFramework} report adjusting for hemoglobin initially, but ultimately excluding it ``in the final analysis as it resulted in failure of model convergence in several bootstrap samples.'' Second, the cloned and longitudinal nature of these data requires models to be fit to data in long, person-interval format. Even with a modest number of subjects and follow-up intervals, it is common for data sets to have millions of rows. In our subsequent analysis of LDs with 52 weekly intervals and about 23,000 subjects, there were about 750,000 rows in the analysis data file (after accounting for events and censoring). Third, bootstrap interval estimation can exhibit poor coverage for rare, binary outcomes such as the incidence outcomes we deal with here. Because the bootstrap resamples from the original data, it assigns zero probability to outcome patterns that are unseen in the original data sample, even if they are possible in the population. For example, if there are no event occurrences in the data by chance, then the bootstrap interval for the true event probability will always be $[0,0]$ regardless of the number of iterations. The difficulty of interval construction for binary outcomes has been a topic of much research \citep{newcombe1998interval,Brown2001,zou2008construction,tang2022mover}, and the bootstrap is not a panacea \citep{WANG20132699}.

There are at least two common alternatives we have seen in practice. The first is the Bayesian (also known as fractional) bootstrap \citep{rubin1981bayesian}. The Bayesian bootstrap avoids resampling subjects altogether. Instead, each Bayesian bootstrap iteration reweights the full set of subjects differently and re-estimates the parameters using the reweighted sample. The variation in the weights across iterations approximates the sampling variability of the estimator. This alleviates the first two concerns with the bootstrap. Sidestepping resampling of subjects eliminates a computational bottleneck. Moreover, because every subject receives a strictly positive weight, if the estimator converges in the full data, it also converges in every Bayesian bootstrap iteration. For this reason, it is known as a ``smoother'' version of the bootstrap \citep{rubin1981bayesian,lancaster2006note}. However, it does not alleviate the third issue since outcome patterns unseen in the original data sample get a weight of zero in every Bayesian bootstrap iteration.

A second alternative is to treat the weights as fixed and base inferences on the estimated sandwich covariance from the weighted outcome model only. While this correctly accounts for dependent observations (i.e., multiple clones of the same subject), it does not account for sampling variability in the weights. We will call this the ``naive'' sandwich estimator. Its use may have stemmed from work by \cite{lunceford2004stratification} showing that, counterintuitively, when the treatment probability model is correctly specified, estimating the weights in the point-treatment setting can only reduce the asymptotic variance of the estimator, so estimated weights are preferred even if the true weight parameters were known. \cite{hernan2000marginal} used these naive sandwich variance estimates in time-varying treatment settings (without cloning) and also referred to the resulting variance estimates as conservative. This practice seems to have carried over to CCW. For example, \cite{gaber2024demystifying} recommend it as one option in addition to the bootstrap. However, we are not aware of a systematic study of its performance in the CCW context, and we address this gap here.

A related approach is based on the stacked sandwich estimator. It is obtained by combining or ``stacking'' the estimating equations of the weight models with the outcome model, then computing the corresponding sandwich estimator of the \textit{entire} set of parameters jointly \citep{boos2013essential,Stefanski2002}. This accounts for sampling variability in the weights. Its use in causal inference dates back at least to \cite{lunceford2004stratification}, but it is a classic way of incorporating uncertainty in nuisance parameter estimates in more general settings. Recently, it has seen a resurgence in the epidemiological literature \citep{Ross2024}. For example, \cite{gaber2024demystifying} mention it as one alternative for CCW analyses but do not carry it out. \cite{zivich2026pooled} describe estimating equations for weighted pooled logistic regressions, compare sandwich estimation with Bayesian bootstrapping, and discuss CCW as a direction for future work. A recent abstract presented at the International Society for Pharmacoepidemiology (ISPE) \citep{ispe2026abstract1847210} found that CCW confidence intervals based on a stacked sandwich estimator were similar to the bootstrap and had nominal coverage. This echoes theoretical results establishing first-order equivalence of sandwich and bootstrap variance estimators \citep{lancaster2006note}. However, large-scale comparisons across complex settings with natural censoring, different initiation probabilities, and event rarity---which we do here---were not reported. In our paper, we examine performance of many other intervals. Our work is also distinct from that of \cite{Limozin2025}, who compare confidence interval estimators for sequential trial emulation methods rather than CCW. While both CCW and sequential emulation are broadly referred to as ``target trial emulation'' methods, these are distinct approaches.

In this paper, we compare six procedures that are variants of the approaches discussed above. Specifically, we consider the bootstrap (with both percentile and bias-corrected and accelerated [BCa] intervals), the Bayesian bootstrap, naive sandwich intervals, and two types of intervals based on a stacked sandwich variance estimator (with Wald and MOVER intervals) in the context of CCW estimation. We do so both in simulations, where the ground truth is known, and in an analysis of the effect of loop diuretic initiation strategies on mortality using Medicare insurance claims data. In the remainder of the paper, we leave a conceptual and implementation-focused review of these methods, along with a detailed discussion of identification, to existing work \citep{gaber2024demystifying,websterclark2024complex,cain2010when,Hernan2018TreatmentDuration,hernan2016specifying}. We instead provide the technical overview needed to discuss interval estimation, which is the focus of this manuscript.

\section{Setting, Notation, and Target Estimands}

We will first lay out notation for the class of settings we deal with in the manuscript. Consider a post-time-zero follow-up period partitioned into $K$ discrete intervals, which we will interchangeably refer to as ``time,'' indexed by $k = 1, 2, \dots, K$. At the most granular level in a typical data set, these may be days but may also represent coarser partitions of the time axis (say, weeks, months, etc.). We observe $n$ subjects indexed by $i = 1, 2, \dots, n$. In typical CCW studies, the data are arranged in long, person-time format. The observed outcome $Y_{ik} \in \{0, 1\}$ indicates whether an event of interest has occurred by time $k$. We will assume events are terminal (e.g., death) and are not precluded by any other competing events during follow-up. However, for the interested reader, in Appendix~\ref{app:competing} we sketch the relatively straightforward extension of the subsequent discussion to a settings with non-terminal events subject to competing risks using results from \cite{Young2020CausalFramework}. By construction, the outcome is monotone in that once the event has occurred by time $k$, it has definitionally occurred by times $k+1, k+2, \dots, K$. That is, $Y_{ik}=1 \Rightarrow Y_{ik+1}=1$ with probability one at any $k$.

We let $A_{ik} \in \{0, 1\}$ denote whether a treatment was initiated by time $k$ for subject $i$. In this paper, we will consider evaluation of two strategies indexed by $s\in\{0,1\}$. However, the subsequent discussion generalizes in a straightforward way to more than two strategies. In the CCW literature, ``strategy'' refers to a specification of which treatment values are allowable at each interval. Let this set of allowable treatments under strategy $s$ be denoted by $\mathcal{A}_{ik}(s) \subseteq \{0, 1\}$. As a running example, we will consider initiation strategies in which patients are permitted to/prohibited from initiating a given treatment within some grace period of the index date. However, CCW can be used to estimate the effects of dynamic strategies as well \citep{cain2010when,neugebauer2012dynamic}.

Let strategy $s=1$ denote the strategy ``Initiate treatment by end of interval $g\in\{1,2,\dots, K\}$''---here the intervals from 1 to $g$ (inclusive) are known as a ``grace period.'' This strategy requires treatment during interval $g$ at the latest, that is, $A_{ig} = 1$. At intervals $j\in \{1,2, \dots, g-1\}$, both initiating and not initiating treatment are consistent with this strategy, so $\mathcal{A}_{ij}(1) = \{0, 1\}$. At subsequent intervals $j\in\{g,g+1, \dots, K\}$, having initiated treatment is the only allowable option: $\mathcal{A}_{ij}(1) = \{1\}$. Similarly, let $s=0$ denote the strategy ``Do not initiate treatment within intervals through $g$.'' Here, $\mathcal{A}_{ij}(0)=\{0\}$ for intervals up through the grace period $j\in\{1,2,\dots, g \}$. Then, for all subsequent intervals patients may or may not initiate as they naturally would so that $\mathcal{A}_{ij}(0)=\{0,1\}$ for  $j\in\{g+1, g+2, \dots, K\}$.

We let $L_{ik}$ denote a $p\times 1$ vector of time-varying covariates updated at intervals $k=1,2,\dots, K$ and let $L_{i0}$ denote a $p_0 \times 1$ vector of time-fixed covariates recorded prior to the start of the first interval. Let $\bar{L}_{ik} = (L_{i0}, L_{i1}, L_{i2}, \dots, L_{ik})^\top$ denote the covariate history of subject $i$ up to and including interval $k$. Similarly, let $\bar{A}_{ik} = (A_{i1},A_{i2}, \dots, A_{ik})^\top$ denote the observed treatment initiation history. Let $Y_k^s$ denote the potential outcome at time $k$ had a subject followed strategy $s$. 

Our target estimand is the difference in the proportion of patients who would experience the event by time $K$ (end of follow-up) had they been treated with strategy $s=1$ versus $s=0$, denoted by $ \Psi = F_K^1 - F_K^0$. Here, $F_K^s = P(Y^s_K = 1)$ is the cumulative incidence under $s$, which can be expressed as

\begin{equation} \label{eq:cuminccc}
  F_K^s = 1 - \prod_{k=1}^K \Big( 1- P(Y_k^s = 1 \mid
  Y_{k-1}^s=0) \Big).
\end{equation}

The quantity $P(Y_k^s = 1 \mid Y_{k-1}^s=0)$ is the discrete-time hazard of the potential outcome under strategy $s$. In the subsequent section, we will review methods for modeling this hazard and obtaining point estimates of the model parameters. The idea is that, once we have the estimates governing this hazard, we can carry out the multiplication above to back out the cumulative incidence.

\section{A Technical Overview of MSM Estimation via CCW}\label{sec:model}

Formally, CCW is a procedure that estimates the parameters of a marginal structural model (MSM) of a potential outcome under strategy $s$. Given the time-to-event nature of the outcome, we will consider the following marginal structural model for the discrete-time hazard which we will hereafter refer to simply as ``the outcome model'':
\begin{equation}\label{eq:mu2}
  \mu_k^{s}(\beta)
  = P\left( Y_{k}^{s} = 1 \mid Y_{k-1}^{s} = 0; \beta \right)
  = \operatorname{expit}\left( V(k, s)^\top \beta \right).
\end{equation}
This is the commonly used discrete-time approximation to the marginal structural Cox model proposed by \cite{hernan2000marginal} and discussed by \cite{cain2010when} within the context of dynamic initiation strategies. Above, $\operatorname{expit}$ refers to the inverse logistic link function, $V(k, s)$ denotes a $q \times 1$ regression design vector formed from $k$ and $s$, and $\beta$ is the corresponding $q \times 1$ vector of parameters. For example, setting $V(k,s) = (1, k, s)^\top$ and letting $\beta=(\beta_0,\beta_1, \beta_2)^\top$ specifies a linear effect of time with a main effect of strategy and with $q=3$: $ V(k, s)^\top \beta = \beta_0 + \beta_1 k + \beta_2 s$. As another example, setting $V(k, s) = (1, I(k = 1), \dots, I(k = K - 1), s)^\top$ specifies interval-specific time effects and a constant effect of strategy with $q=K+1$. Since specification is application-specific, we leave this and subsequent regression design vectors in general form.

Throughout, we assume that the usual causal assumptions \citep{cain2010when}---including sequential conditional exchangeability of treatment initiation and sequential conditional positivity---hold. Under these assumptions and correct model specifications, it is known that a consistent estimator of the outcome model parameters, $\beta$, is obtained via M-estimation \citep{boos2013essential}. For a fixed $\gamma$ (to be defined subsequently) at its true value, M-estimation sets $\hat \beta$ to be the parameter value that solves the $q\times 1$ estimating equation $\sum_{i=1}^{n} m_i^{Y}(\beta, \gamma) = 0_q$, where $0_q$ is the $q \times 1$ vector of zeros. Here, $m_i^{Y}(\beta, \gamma)$ is the $i$th subject's contribution to the equation,

\begin{equation}\label{eq:ee2}
  m_i^{Y}(\beta, \gamma) =
  \sum_{s \in \{0, 1\}} \sum_{k=1}^{K}
  \left(1 - Y_{i,k-1}\right) W_{ik}^{s}(\gamma) \, V(k, s)
  \left\{ Y_{ik} - \mu_k^{s}(\beta) \right\}.
\end{equation}
Note that each subject contributes one term for each interval in which they are at risk, i.e., $\left(1 - Y_{i,k-1}\right) = 1$.
The weights $W_{ik}^{s}(\gamma)$ are given by

\begin{equation}\label{eq:W2}
  W_{ik}^{s}(\gamma) =
  \frac{\prod_{j=1}^{k} I\left\{A_{ij} \in \mathcal{A}_{ij}(s)\right\}}
  {\prod_{j=1}^{k} p_{ij}^{s}(\gamma)}.
\end{equation}

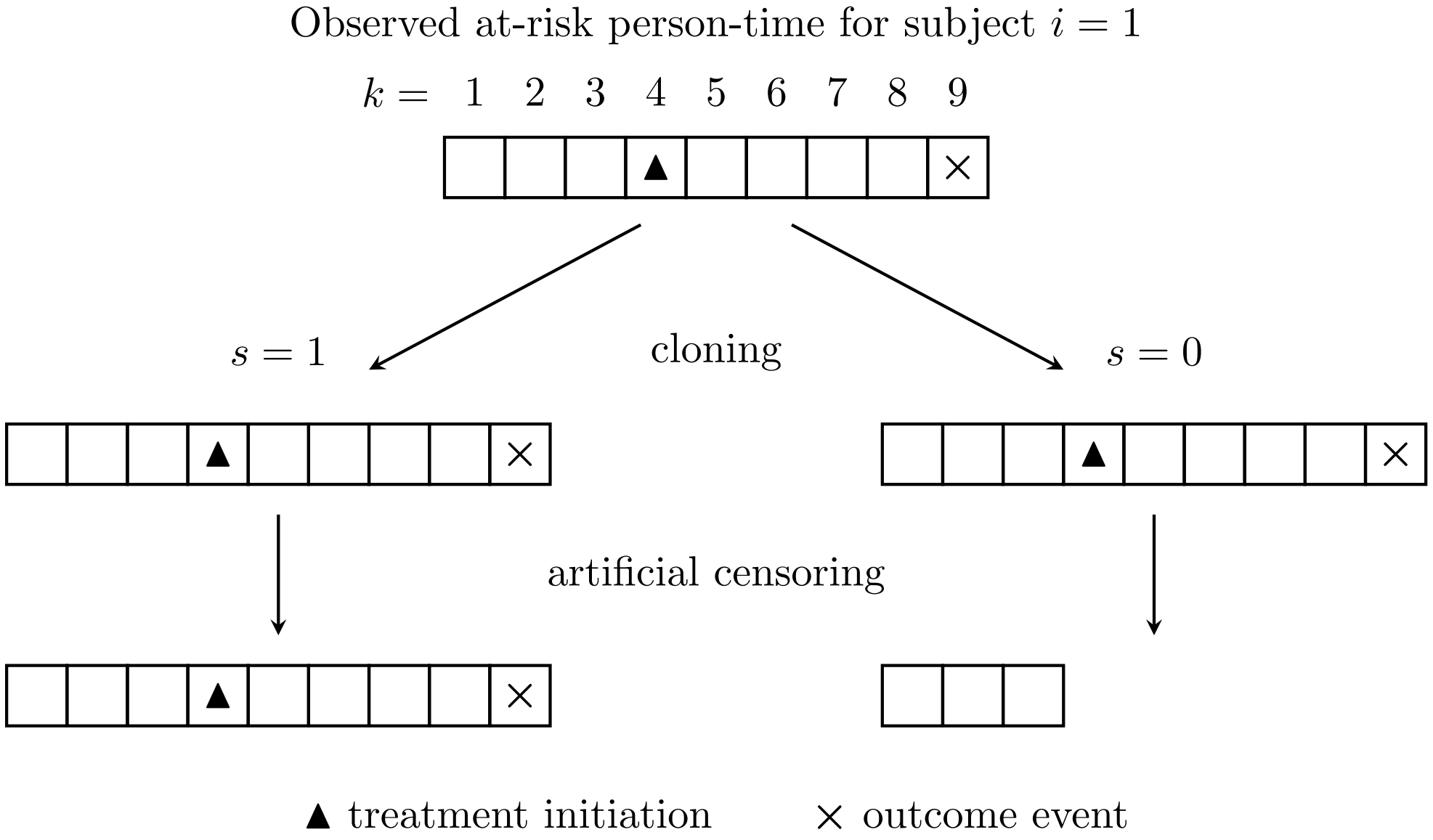
\begin{figure}
  \centering
  \begin{tikzpicture}[x=0.55cm, y=0.55cm, >=stealth]
    \newcommand{\personrow}[3]{
      \foreach \k in {1,...,#3} {
        \draw[thick] (#1 + \k - 1, #2) rectangle (#1 + \k, #2 + 1);
      }
    }
    \newcommand{\initiation}[3]{
      \node at (#1 + #3 - 0.5, #2 + 0.5) {$\blacktriangle$};
    }
    \newcommand{\event}[3]{
      \node at (#1 + #3 - 0.5, #2 + 0.5) {$\boldsymbol{\times}$};
    }

    \node at (11.75, 11.6) {Observed at-risk person-time for subject $i = 1$};
    \node[left] at (7.25, 10.5) {$k =$};
    \foreach \k in {1,...,9} {
      \node at (7.25 + \k - 0.5, 10.5) {\k};
    }
    \personrow{7.25}{8.75}{9}
    \initiation{7.25}{8.75}{4}
    \event{7.25}{8.75}{9}

    \draw[->, thick] (10.5, 8.3) -- (6, 5.9);
    \draw[->, thick] (13, 8.3) -- (17.5, 5.9);
    \node at (11.75, 6.2) {cloning};
    \node at (4.5, 6.2) {$s = 1$};
    \node at (19, 6.2) {$s = 0$};
    \personrow{0}{4}{9}
    \initiation{0}{4}{4}
    \event{0}{4}{9}
    \personrow{14.5}{4}{9}
    \initiation{14.5}{4}{4}
    \event{14.5}{4}{9}

    \draw[->, thick] (4.5, 3.5) -- (4.5, 1.5);
    \draw[->, thick] (19, 3.5) -- (19, 1.5);
    \node at (11.75, 2.5) {artificial censoring};
    \personrow{0}{0}{9}
    \initiation{0}{0}{4}
    \event{0}{0}{9}
    \personrow{14.5}{0}{3}

    \node at (11.75, -1.5)
      {$\blacktriangle$ treatment initiation \qquad
       $\boldsymbol{\times}$ outcome event};
  \end{tikzpicture}
  \caption{Cloning and artificial censoring for one example subject, say, $i=1$. Here, $s=1$ denotes a strategy mandating initiation within a grace period of $g=4$ intervals and $s=0$ mandates no initiation within this grace period. This subject initiates treatment at
  interval $k = 4$ and has the outcome at $k = 9$. Their at-risk person-time is copied once for each strategy (cloning) because, in intervals $k\in\{1,2,3\}$, their observed treatment trajectory is consistent with both strategies. The clone assigned to strategy $s = 1$ (initiate within the grace period) is  consistent with its strategy throughout and keeps all of its person-time. The clone assigned to strategy $s = 0$ (do not initiate during the grace period) deviates from its strategy by initiating at $k = 4$, so its person-time from $k = 4$ onward is excluded (artificial censoring).}
  \label{fig:ccw}
\end{figure}

The numerator of the weight is an indicator function that equals 1 only if subject $i$'s treatment at every interval $j \le k$ is consistent with the treatments allowable under strategy $s$, $\mathcal{A}_{ij}(s)$. Thus, the weight ensures that only person-intervals consistent with strategy $s$ contribute to the estimating function. In the CCW literature, this is referred to as ``artificial censoring.'' It is artificial because we \textit{do} have data in intervals after a subject deviates, but we exclude them from the estimating equation. Note that each subject $i$ may contribute information to both strategies at interval $k$ (sum over $s\in\{0,1\}$ in \eqref{eq:ee2}) if their person-time is consistent with both strategies. This possible duplication of person-time is referred to as ``cloning'' and is precisely what avoids the immortal time bias discussed in the introduction. See Figure \ref{fig:ccw} for a visualization of the cloning and censoring procedure at play. The selection bias induced by artificial censoring is then corrected for by the denominator of the weight, which is the probability of having a treatment consistent with strategy $s$, $p_{ij}^{s}(\gamma)$. This process of cloning, artificial censoring, and inverse weighting gives the method its name.

In $p_{ij}^{s}(\gamma)$, $\gamma$ is the parameter vector of the model governing the \textit{observed} conditional treatment initiation probability. We denote the model for this probability with $\pi_k$ to distinguish it from the probability of being consistent with strategy $s$, $p^{s}_k$:
\begin{equation} \label{eq:trt_probbb}
   \pi_{k}(\gamma)=P\left( A_{k} = 1 \mid \bar{A}_{k-1}, \bar{L}_{k},Y_{k-1} =
   0; \gamma
   \right) = \operatorname{expit}\left( X_{k}^{A\top} \gamma \right).
\end{equation}
That is, this is the conditional probability of initiating a treatment at time $k$ among those who are at risk of the outcome given treatment and covariate history $(\bar{A}_{k-1}, \bar{L}_{k})$. Analogous to $V(k,s)$, here $X_{k}^{A}$ is a $d_A \times 1$ design vector, formed from $k$, $\bar{A}_{k-1}$, and $\bar{L}_{k}$. Inclusion of interactions, main effects, different functional forms of time and other modeling choices all correspond to different specifications of $X_{k}^A$. The parameter $ \gamma$ is the corresponding $d_A \times 1$ vector of regression coefficients. When $\pi_{k}(\gamma)$ is evaluated at a particular subject's history, we will denote it as $\pi_{ik}(\gamma)$.

To see how, for a subject $i$ at interval $j$, $p_{ij}^{s}(\gamma)$ in Equation \eqref{eq:W2} is expressed in terms \eqref{eq:trt_probbb}, consider what it means to be consistent with the grace period initiation strategy $s=1$ in intervals $j\in\{1,2,\dots, g-1\}$. In these intervals both initiating \textit{and} not initiating are allowable, $\mathcal{A}_{ij}(1)=\{0,1\}$. Therefore, $p_{ij}^{1}(\gamma) = \pi_{ij}(\gamma) + (1-\pi_{ij}(\gamma)) = 1$.

In interval $j=g$, only initiating is consistent with strategy $s=1$ and so at $j=g$ for subjects who have not yet initiated, we have $  p_{ij}^{1}(\gamma) =   \pi_{ij}(\gamma) $. A patient $i$ who initiates at interval $g$ will, in intervals $j\in\{g+1,g+2,\dots, K\}$, have probability 1 of being consistent with the strategy: $ p_{ij}^{1}(\gamma) =  \pi_{ij}(\gamma) = 1 $. This is because $A_{ig}=1$ for these subjects and treatment initiation is monotone. Similarly, consider the meaning of being consistent with the grace period initiation strategy $s=0$ in intervals $j\in\{1,2,\dots, g\}$. Under this strategy, remaining off treatment is the only allowable option in these intervals, $\mathcal{A}_{ij}(0)=\{0\}$. Therefore, under $s=0$ at these intervals, $p_{ij}^{0}(\gamma) = (1-\pi_{ij}(\gamma))$. Since $s=0$ does not prohibit treatment after the grace period,  under this strategy $p_{ij}^{0}(\gamma) = 1 $ at all intervals after $g$.

Given an estimator $\hat \beta$ (again, treating $\gamma$ as fixed at its true value for now) obtained by solving the aforementioned estimating equation, we can obtain a consistent estimator of each term of $\Psi$ by plugging $\hat \beta$ and our MSM into Equation \eqref{eq:cuminccc} and evaluating the cumulative product $\hat F_K^s = 1 - \prod_{k=1}^K \Big( 1-  \mu_k^{s}( \hat \beta) \Big)$. Doing this under both strategies and taking the difference yields $\hat \Psi = \hat F_K^1 - \hat F_K^0$.

\subsection{Natural Censoring Weights and Trimming}\label{sec:censoring}

In practice, we rarely have perfect follow-up across all $K$ intervals since some patients may drop out of the data at an earlier interval. This induces a monotone missingness structure: data at all times on and after censoring are missing. In the CCW literature this is referred to as ``natural'' censoring, to distinguish it from the ``artificial censoring'' described earlier.

We define $C_{ik} \in \{0, 1\}$ to be an indicator of whether subject $i$ has been naturally censored by interval $k$. In settings with natural censoring, the estimating equation \eqref{eq:ee2} uses a modified weight

\begin{equation}\label{eq:W3}
  W_{ik}^{s}(\gamma, \alpha) =
  \frac{\left(1 - C_{ik}\right)
  \prod_{j=1}^{k} I\left\{A_{ij} \in \mathcal{A}_{ij}(s)\right\}}
  {\prod_{j=1}^{k} p_{ij}^{s}(\gamma) \left\{1 - \eta_{ij}(\alpha)\right\}}.
\end{equation}

This weight is nonzero only while the subject is \textit{both} uncensored \textit{and} consistent with strategy $s$, and it is used in the remainder of this document. Just as we inverse-weighted to account for selection bias induced by artificial censoring, now we also inverse weight by the probability of remaining uncensored to adjust for selection bias induced by restricting to uncensored person-intervals. A model for this probability is given by
\begin{equation}\label{eq:eta}
  \eta_{k}(\alpha) = P\left( C_{k} = 1 \mid C_{k-1} = 0, Y_{k-1} = 0,
  \bar{A}_{k}, \bar{L}_{k}; \alpha \right)
  = \operatorname{expit}\left( X_{k}^{C\top} \alpha \right).
\end{equation}
Specifically, this is a model for the discrete-time hazard of censoring. Here $X_{k}^{C}$ is a $d_C \times 1$ design vector formed from $k$, $\bar{A}_{k}$, and $\bar{L}_{k}$ analogous to $X_{k}^A$ and $V(k,s)$. The parameter $\alpha$ is the corresponding $d_C \times 1$ vector of regression coefficients. When evaluated at a particular subject's history, it will be denoted as $\eta_{ik}(\alpha)$.

We therefore modify the treatment model $\pi_{k}(\gamma)$ to additionally condition on being uncensored, $C_{k-1}=0$. Since the outcome estimating function~\eqref{eq:ee2} now depends additionally on $\alpha$, we will now also index it by $\alpha$,  $m_i^{Y}(\beta, \gamma, \alpha)$. As before, if all three models are correctly specified and $\alpha$ and $\gamma$ are both fixed at their truth, then the solution, $\hat \beta$, to \eqref{eq:ee2} is a consistent estimator of the parameters of the outcome model, yielding a consistent estimator of $\Psi$ under natural censoring. This, however, requires additional sequential conditional exchangeability and positivity assumptions about the hazard of $C_k$. Specifically, it requires that the hazard does not depend on future potential outcomes and that one minus the hazard is bounded away from 0 at every time $k$.

A common issue in CCW is that person-times with very low conditional probabilities of following the strategy receive large weights, because the denominator of $W_{ik}^{s}(\gamma, \alpha)$ goes to zero. A common fix is to ``trim'' the weights according to a threshold, $\tau$. A variety of other ad hoc threshold approaches have been proposed in the literature---including time-specific thresholds and percentile-based thresholds---but we maintain this constant threshold, $\tau$, throughout. That is, we use the modified weight $W_{ik}^{s, \tau}(\gamma, \alpha) = \min \Big(\tau, W_{ik}^{s}(\gamma, \alpha) \Big)$. This is essentially an ad hoc way of controlling the bias-variance trade-off. A threshold of $\tau=1$ eliminates variability in the weights. However, it also implies that $W_{ik}^{s, 1}(\gamma, \alpha)=1$ for all person-times. This induces bias since we are not weighting at all. It is often recommended to report estimates across a range of thresholds.

\section{Methods for Interval Estimation with Unknown Weights} 

In applications, the true weight parameters $\gamma$ and $\alpha$ are unknown. So, even if the treatment and censoring models' functional forms are correctly specified, these parameters must be estimated from the data. In order to estimate these, we run two logistic regressions: one for the discrete-time hazard of observed treatment initiation and another for the discrete-time hazard of censoring. This yields $\hat \gamma$ and $\hat \alpha$, respectively. Under the hood, standard regression software does this by solving the estimating equations $\sum_{i=1}^{n} m_i^{A}(\gamma) = 0_{d_A}$ and $\sum_{i=1}^{n} m_i^{C}(\alpha) = 0_{d_C}$ to get $\hat \gamma$ and $\hat \alpha$, respectively. The contributions of subject $i$ to the estimating equations being summed are the following estimating functions
\begin{align}
  m_i^{A}(\gamma) &= \sum_{k=1}^{K} R_{ik}^{A} X_{ik}^{A}
  \left\{ A_{ik} - \pi_{ik}(\gamma) \right\} \quad \text{and} \quad
  m_i^{C}(\alpha) = \sum_{k=1}^{K} R_{ik}^{C} X_{ik}^{C}
  \left\{ C_{ik} - \eta_{ik}(\alpha) \right\}.
\end{align}
Above, $R_{ik}^{A} = \left(1 - A_{i,k-1}\right) \left(1 - C_{i,k-1}\right)\left(1 - Y_{i,k-1}\right)$ and $R_{ik}^{C} = \left(1 - C_{i,k-1}\right) \left(1 - Y_{i,k-1}\right)$ are indicators of being at risk of treatment initiation and censoring, respectively, at interval $k$. In words: in each interval $k$, we use the subjects still at risk of the event (treatment or censoring) to estimate the conditional probability of the event occurring at that interval. Patients contribute information to the parameters for as many intervals as they are at risk.

Once these equations are solved, $\hat \gamma$ and $\hat \alpha$ can be plugged into  $W_{ik}^{s}(\gamma, \alpha)$. This estimated weight, $W_{ik}^{s}(\hat \gamma, \hat \alpha)$, replaces the true weight in Equation \eqref{eq:ee2}, which will then be solved to produce $\hat \beta$. While this yields a consistent point estimator $\hat \beta$ of $\beta$, producing confidence intervals is more difficult. This is because sampling variability in $\hat \gamma$ and $\hat \alpha$ must be reflected in the variance estimator of $\hat \beta$.

\subsection{Bootstrap Inference with Unknown Weight Models}

The most straightforward way of accomplishing this is through the nonparametric bootstrap. This procedure resamples subjects (not person-times) $i=1, 2, \dots, n$ with replacement many times. With each resampled data set, $\hat\gamma$ and $\hat\alpha$ are re-estimated by solving their respective estimating equations. The estimating equation in \eqref{eq:ee2} is then solved with these new weights, $W_{ik}^{s}(\hat \gamma, \hat \alpha)$,  to get an estimate $\hat \beta$. These estimates are then used to compute the cumulative incidence under each strategy and the contrast $\hat \Psi$. The \textit{entire} process is repeated many times, yielding a set of estimates for $F_K^1$, $F^0_K$, and $\Psi$. The 2.5th and 97.5th percentiles of these estimated values across bootstrap draws form the endpoints of an estimated 95\% confidence interval for each quantity.

This way of forming the interval is known as the percentile method and is the most common approach. However, in cases with rare outcomes, the distribution of the bootstrap draws may be skewed or centered away from the point estimate $\hat \Psi$ computed from the full data. This makes the bias-corrected and accelerated (BCa) bootstrap interval \citep{efron1987better} an attractive alternative. It differs from the percentile method by first adjusting the draws for skewness and center shifts using an estimated ``acceleration constant'' before computing the lower and upper endpoints.

The Bayesian bootstrap is computationally lighter because it avoids repeated resampling of subjects. It recognizes that the nonparametric bootstrap is a kind of weighting itself: if sampling with replacement selects the same subject three times, it is as if we are weighting their person-times by a factor of three. Thus, in each iteration, the Bayesian bootstrap does a fractional version of this by drawing a set of weights $(\xi_1, \xi_2, \dots, \xi_n)$ independently from an exponential distribution with rate one. The $i$th term of the estimating function contributions for all three parameter vectors is weighted by $\xi_i$. This weighted set of estimating functions is solved to obtain $\hat \beta$. Each iteration uses a different draw of weights, leading to different values of $\hat \beta$ and, therefore, of $\hat F_K^s$ and $\hat \Psi$. Again, the 2.5th and 97.5th percentiles of these estimated values across bootstrap draws form the endpoints of an estimated 95\% confidence interval.

\subsection{Inference Using the Naive and Stacked Sandwich Variances}\label{sec:sandwich}

An alternative and well-known technique for incorporating uncertainty in nuisance parameters ($\gamma$ and $\alpha$, in this case) when estimating parameters of interest, $\beta$, is to compute the estimated sandwich covariance matrix. We will now describe the procedure. Let $\omega = \left( \gamma^{\top}, \alpha^{\top}, \beta^\top \right)^\top$ denote the combined column-vector of parameters for the treatment model, natural censoring model, and MSM, respectively. This vector is necessarily of length $d = d_A + d_C + q$. The procedure begins by ``stacking'' \citep{boos2013essential} the estimating equations of the three parameter vectors together into a $d\times 1$ vector
\begin{equation}\label{eq:psi}
  \psi_i(\omega) =
  \begin{pmatrix}
    m_i^{A}(\gamma)^\top, &  
    m_i^{C}(\alpha)^\top, & 
    m_i^{Y}(\beta, \gamma, \alpha)^\top
  \end{pmatrix}^\top.
\end{equation}
The point estimate $\hat{\omega}=\left( \hat \gamma^{\top}, \hat \alpha^{\top}, \hat \beta^\top \right)^\top$ is obtained by solving the stacked estimating equation $\sum_{i=1}^{n} \psi_i(\hat{\omega}) = 0_d$ simultaneously. The estimated ``sandwich'' covariance matrix is obtained by computing $\widehat{\operatorname{Cov}}(\hat{\omega}) = \frac{1}{n}   \hat{\mathbb{A}}^{-1} \hat{\mathbb{B}} \hat{\mathbb{A}}^{-\top}$. Here, the   ``bread'' and ``meat'' of the estimator are respectively given by
\begin{equation}
  \hat{\mathbb{A}} = \frac{1}{n} \sum_{i=1}^{n}
  \left. -\frac{\partial \psi_i(\omega)}{\partial \omega^\top}
  \right|_{\omega = \hat{\omega}}
  \qquad \text{ and } \quad
  \hat{\mathbb{B}} = \frac{1}{n} \sum_{i=1}^{n}
  \psi_i(\hat{\omega}) \psi_i(\hat{\omega})^\top,
\end{equation}
where $\hat{\mathbb{A}}$ and $\hat{\mathbb{B}}$ are $d \times d$ matrices. The covariance matrix of $\hat{\beta}$ is the lower-right $q \times q$ block of the larger covariance matrix  $\widehat{\operatorname{Cov}}(\hat{\omega})$, which we denote by $\hat{\Sigma}_\beta$. The variance estimates of each component of the MSM parameter estimate $\hat \beta$ are given in the diagonal entries of $\hat{\Sigma}_\beta$. Because we computed them jointly, sampling variability in $\hat\gamma$ and $\hat \alpha$ is reflected in the variance estimate of $\hat \beta$. Unlike the bootstrap methods, this reduces computational burden by avoiding repeatedly fitting models across iterations. Finally, because we are using canonical exponential family models (pooled logistic regressions), the derivatives in $\hat{\mathbb{A}}$ are available in closed form, and so can be computed much faster than the bootstrap.

Finally, recall that our interest is usually in making inferences about the cumulative incidence $F_K^s$ for each $s$, or the contrast $\Psi$ across $s=1$ and $s=0$. As shown earlier, these are just functions of $\hat \beta$. Therefore, having $\hat{\Sigma}_\beta$, we can compute variance estimates for these quantities using the first-order delta method, which we detail in Appendix \ref{app:second}. These variance estimates are used to construct 95\% confidence intervals using the usual Wald approach---i.e., taking endpoints to be $\pm1.96$ times the square root of the estimated sandwich variance. For $\hat F_K^s$, we did this on the complementary log-log scale and back-transformed the endpoints so that they remain in the range $(0,1)$. For $\hat \Psi$, we formed the Wald interval on the original scale, which is reasonable if the estimate is away from the bounds of $-1$ and $1$.

Note that $\hat \Psi = \hat F_K^1 - \hat F_K^0$ is an estimator of a difference in two proportions: the cumulative incidences of the outcome under the two strategies. Confidence interval estimation for such differences is notoriously difficult when one of the proportions is near the bounds of 0 or 1. In particular, Wald-type intervals are known to have poor coverage in these scenarios \citep{newcombe1998interval}. With a rare outcome, for example, $F_K^s$ may be close to 0 under one or both strategies. As an alternative to the Wald interval for $\Psi$, we therefore also consider the method of variance estimates recovery (MOVER) \citep{zou2008construction, tang2022mover}, which builds a confidence interval for a difference from separate confidence intervals for each of its two terms. Let $(\hat \ell^s, \hat u^s)$ denote the 95\% stacked sandwich interval for $F_K^s$, formed on the complementary log-log scale as described above so that it respects the bounds of $(0,1)$. Following \citet[Equation~1]{tang2022mover}, the MOVER interval for $\Psi$, which we label hereafter the ``sandwich MOVER'' interval, has lower and upper endpoints, respectively, given by 
\begin{equation*}
  \hat \Psi - \sqrt{\left(\hat F_K^1 - \hat \ell^1\right)^2 + \left(\hat u^0 - \hat F_K^0\right)^2}
  \quad \text{and} \quad
  \hat \Psi + \sqrt{\left(\hat u^1 - \hat F_K^1\right)^2 + \left(\hat F_K^0 - \hat \ell^0\right)^2}.
\end{equation*}
Because the intervals for $F_K^1$ and $F_K^0$ need not be symmetric about their point estimates, the MOVER interval for $\Psi$ need not be symmetric either. This form of the interval treats $\hat F_K^1$ and $\hat F_K^0$ as uncorrelated and so the resulting interval is conservative if they are positively correlated.

The ``naive sandwich estimator'' mentioned in the introduction corresponds to the same process, but where the bread and meat are formed using only the estimating equation contributions from the outcome model, $m_i^Y(\beta, \hat \gamma, \hat \alpha)$, rather than contributions from all models, $\psi_i(\omega)$. This does allow for dependent observations (multiple clones of the same subject); however, it does not account for sampling variability in $\hat \alpha$ and $\hat \gamma$.  Nevertheless, in this way we can get a naive sandwich estimator $\hat{\Sigma}_{\beta, \text{naive}}$. A first-order delta method can again be applied to back out naive sandwich variances for the cumulative incidences and contrasts. The naive sandwich is easily computable in \texttt{R} using the \texttt{vcovCL} function with argument \texttt{type = "HC0"} in the \texttt{sandwich} package.

\section{Simulation Experiments}

We conducted a simulation study to assess the performance of the various interval estimators described in the last section. Key metrics by which we judge interval performance include empirical coverage and average width across 1,000 simulation runs. Ideally, interval estimators with a nominal coverage rate of 95\% should have a similar empirical coverage up to a Monte Carlo simulation error for realistic sample sizes. Similarly, between two estimators with nominal coverage, we would prefer the one that achieves this with a smaller width (modulo computational constraints). In order to keep the simulation study computationally tractable, we simulated data for $n=500$ subjects across a maximum of $K=12$ (say, monthly) intervals. We evaluated strategies ``do not initiate within the grace period'' strategy and the ``initiate within the grace period'' strategy, with $g=4$, denoted $s=0$ and $s=1$, respectively. We considered estimators for $F_K^1, F_K^0$, and $\Psi$. The synthetic data involve two time-varying covariates $L_{ik}=(L_{i1k}, L_{i2k})$ that were simulated jointly from a bivariate normal distribution, sequentially given previous values $L_{i,k-1}$ and $A_{i,k-1}$ to capture treatment-covariate feedback over time. Additionally there was a single baseline Gaussian covariate $L_{i0}$. The simulated data were subject to natural censoring. Both censoring and treatment at each time point $k$ were simulated conditional on $L_{ik}$. A binary event indicator, $Y_{ik}$, at time $k$ was also simulated conditional on $L_{ik}$ and $A_{ik}$. The treatment and natural censoring models were correctly specified in all scenarios, and the MSM used $V(k, s) = (1, s, k, k^2, sk, sk^2)^\top$.

We simulated data in three scenarios. In the first scenario (``Many Initiators''), data were simulated so that the conditional probability (hazard) of treatment initiation was about 20\% in every interval. Thus, we expect more subjects to be consistent with the strategy $s=1$ and fewer subjects to be consistent with strategy $s=0$. In the second scenario (``Few Initiators''), the hazard of initiation was the same except at the last interval of the grace period, $k=g=4$, where it was reduced to about 10\%, so that there were few initiators at that interval. We have found that such scenarios arise often in practice. In this setting, we would expect larger weights and fewer patients to have trajectories consistent with strategy $s=1$. In the third scenario (``Rare Outcome''), treatment initiation and censoring were simulated as in the ``Many Initiators'' scenario, but the outcome hazard had a lower intercept and a strongly protective effect of treatment, so that the outcome is rare under strategy $s=1$: the true cumulative incidences are $F_K^1 = 0.041$ and $F_K^0 = 0.119$. With few events under $s=1$, the sampling distributions of the estimators are skewed and $F_K^1$ is close to its lower bound of 0. Throughout, we computed the six interval estimators (Table~\ref{tab:sim_untrimmed}) as well as their trimmed counterparts with $\tau=10$ (Table~\ref{tab:sim_trimmed}). Bootstraps were run using 1,000 iterations in each simulated data set. Overall, we analyze results across 1,000 simulated data sets. For context, with 1,000 simulation runs, the Monte Carlo standard deviation of an interval covering is $\sqrt{\frac{0.95 \times 0.05}{1000}}  \approx 0.0069$, assuming a true coverage of 0.95. So, empirical coverages between $0.9362$ and $0.9638$ are within two Monte Carlo standard deviations of $0.95$. In the tables, coverage rates outside this range are flagged with asterisks.

\begin{table}[h!]
\centering
\small
\setlength{\tabcolsep}{4pt}
\caption{Simulation results with untrimmed weights over 1{,}000 simulated data sets per scenario: mean point estimate (Mean), average width of the 95\% confidence interval relative to that of the stacked sandwich (Rel.\ width) and coverage of the 95\% confidence interval (Cov.) for $F_K^1$, $F_K^0$ and $\Psi = F_K^1 - F_K^0$. True values are given in each panel heading. Coverage marked with $^*$ is more than two Monte Carlo standard deviations from 0.95, i.e., outside [0.9362, 0.9638]. The sandwich MOVER interval for $F_K^s$ is the stacked sandwich interval, so only its $\Psi$ results are shown. The average widths of the stacked sandwich intervals for $F_K^1$, $F_K^0$ and $\Psi$ are 0.139, 0.156 and 0.191 in the ``Many Initiators'' scenario, 0.177, 0.146 and 0.216 in the ``Few Initiators'' scenario, and 0.042, 0.106 and 0.095 in the ``Rare Outcome'' scenario.}
\label{tab:sim_untrimmed}
\begin{tabular}{lccccccccc}
\toprule
 & \multicolumn{3}{c}{$F_K^1$} & \multicolumn{3}{c}{$F_K^0$}
  & \multicolumn{3}{c}{$\Psi$} \\
\cmidrule(lr){2-4} \cmidrule(lr){5-7} \cmidrule(lr){8-10}
 & & Rel. & & & Rel. & & & Rel. & \\
Method & Mean & width & Cov. & Mean & width & Cov.
  & Mean & width & Cov. \\
\midrule
\multicolumn{10}{l}{\textit{Many Initiators}
  (truth: $F_K^1 = 0.350$,
  $F_K^0 = 0.454$,
  $\Psi = -0.104$)} \\
Stacked sandwich &
  0.350 & 1.000 & 0.934$^*$ &
  0.453 & 1.000 & 0.926$^*$ &
  $-$0.102 & 1.000 & 0.939 \\
Sandwich MOVER &
  -- & -- & -- &
  -- & -- & -- &
  $-$0.102 & 1.100 & 0.956 \\
Naive sandwich &
  0.350 & 1.011 & 0.939 &
  0.453 & 1.071 & 0.943 &
  $-$0.102 & 1.059 & 0.954 \\
Bootstrap &
  0.350 & 0.993 & 0.932$^*$ &
  0.453 & 1.007 & 0.931$^*$ &
  $-$0.102 & 0.999 & 0.938 \\
Bootstrap BCa &
  0.350 & 1.015 & 0.927$^*$ &
  0.453 & 1.012 & 0.926$^*$ &
  $-$0.102 & 1.006 & 0.918$^*$ \\
Bayesian bootstrap &
  0.350 & 0.976 & 0.928$^*$ &
  0.453 & 0.980 & 0.924$^*$ &
  $-$0.102 & 0.974 & 0.922$^*$ \\
\midrule
\multicolumn{10}{l}{\textit{Few Initiators}
  (truth: $F_K^1 = 0.349$,
  $F_K^0 = 0.455$,
  $\Psi = -0.106$)} \\
Stacked sandwich &
  0.351 & 1.000 & 0.902$^*$ &
  0.454 & 1.000 & 0.945 &
  $-$0.102 & 1.000 & 0.919$^*$ \\
Sandwich MOVER &
  -- & -- & -- &
  -- & -- & -- &
  $-$0.102 & 1.082 & 0.943 \\
Naive sandwich &
  0.351 & 1.021 & 0.918$^*$ &
  0.454 & 1.071 & 0.965$^*$ &
  $-$0.102 & 1.053 & 0.942 \\
Bootstrap &
  0.351 & 1.011 & 0.918$^*$ &
  0.454 & 1.006 & 0.947 &
  $-$0.102 & 1.009 & 0.930$^*$ \\
Bootstrap BCa &
  0.351 & 1.068 & 0.912$^*$ &
  0.454 & 1.009 & 0.943 &
  $-$0.102 & 1.037 & 0.915$^*$ \\
Bayesian bootstrap &
  0.351 & 0.948 & 0.894$^*$ &
  0.454 & 0.982 & 0.936$^*$ &
  $-$0.102 & 0.955 & 0.906$^*$ \\
\midrule
\multicolumn{10}{l}{\textit{Rare Outcome}
  (truth: $F_K^1 = 0.041$,
  $F_K^0 = 0.119$,
  $\Psi = -0.078$)} \\
Stacked sandwich &
  0.041 & 1.000 & 0.946 &
  0.118 & 1.000 & 0.940 &
  $-$0.077 & 1.000 & 0.924$^*$ \\
Sandwich MOVER &
  -- & -- & -- &
  -- & -- & -- &
  $-$0.077 & 1.230 & 0.969$^*$ \\
Naive sandwich &
  0.041 & 1.001 & 0.946 &
  0.118 & 1.046 & 0.952 &
  $-$0.077 & 1.042 & 0.934$^*$ \\
Bootstrap &
  0.041 & 0.949 & 0.924$^*$ &
  0.118 & 0.973 & 0.933$^*$ &
  $-$0.077 & 0.997 & 0.927$^*$ \\
Bootstrap BCa &
  0.041 & 1.011 & 0.935$^*$ &
  0.118 & 1.021 & 0.937 &
  $-$0.077 & 1.062 & 0.927$^*$ \\
Bayesian bootstrap &
  0.041 & 0.943 & 0.923$^*$ &
  0.118 & 0.948 & 0.929$^*$ &
  $-$0.077 & 0.970 & 0.922$^*$ \\
\bottomrule
\end{tabular}
\end{table}

We see that, among untrimmed estimators in the ``Many Initiators'' scenario (Table~\ref{tab:sim_untrimmed}), the average point estimate across runs are very close to the truth for both cumulative incidences and their difference. In terms of relative width, the bootstrap percentile interval had a width and empirical coverage nearly identical to the stacked sandwich interval.  This is in line with the large sample equivalence of the two established by \cite{lancaster2006note} in non-CCW linear model settings. However, the stacked sandwich interval is computed at a fraction of the cost---average run time of 0.20 seconds versus 6.9 minutes. The naive sandwich estimator had essentially the same run time as the stacked version. However, because it does not account for weight variability, it has wider intervals relative to the stacked version and the bootstrap percentile interval, on average. It is worth noting that the BCa interval has a very similar average width to the bootstrap percentile interval in this setting. The Bayesian bootstrap is less computationally intensive than the bootstrap percentile method (taking 1.8 minutes on average). It produces tighter intervals than the bootstrap percentile method, which is not surprising because it is a ``smoother'' version of the latter. Importantly, however, this comes at the cost of undercoverage in finite samples---yielding less than .95 empirical coverage for all three estimands. The stacked sandwich interval with the MOVER modification for $\Psi$ is the widest but maintains an estimated coverage probability within two Monte Carlo standard deviations of 0.95.

\begin{table}[h!]
\centering
\small
\setlength{\tabcolsep}{4pt}
\caption{Simulation results with weights trimmed at 10. Columns, panel headings and the marking of coverage are as in Table~\ref{tab:sim_untrimmed}; widths are relative to the stacked sandwich with trimmed weights. The average widths of the stacked sandwich intervals for $F_K^1$, $F_K^0$ and $\Psi$ are 0.129, 0.149 and 0.178 in the ``Many Initiators'' scenario, 0.140, 0.142 and 0.180 in the ``Few Initiators'' scenario, and 0.042, 0.101 and 0.090 in the ``Rare Outcome'' scenario.}
\label{tab:sim_trimmed}
\begin{tabular}{lccccccccc}
\toprule
 & \multicolumn{3}{c}{$F_K^1$} & \multicolumn{3}{c}{$F_K^0$}
  & \multicolumn{3}{c}{$\Psi$} \\
\cmidrule(lr){2-4} \cmidrule(lr){5-7} \cmidrule(lr){8-10}
 & & Rel. & & & Rel. & & & Rel. & \\
Method & Mean & width & Cov. & Mean & width & Cov.
  & Mean & width & Cov. \\
\midrule
\multicolumn{10}{l}{\textit{Many Initiators}
  (truth: $F_K^1 = 0.350$,
  $F_K^0 = 0.454$,
  $\Psi = -0.104$)} \\
Stacked sandwich &
  0.352 & 1.000 & 0.944 &
  0.452 & 1.000 & 0.932$^*$ &
  $-$0.101 & 1.000 & 0.942 \\
Sandwich MOVER &
  -- & -- & -- &
  -- & -- & -- &
  $-$0.101 & 1.115 & 0.961 \\
Naive sandwich &
  0.352 & 1.010 & 0.949 &
  0.452 & 1.069 & 0.950 &
  $-$0.101 & 1.060 & 0.954 \\
Bootstrap &
  0.352 & 0.992 & 0.944 &
  0.452 & 1.000 & 0.929$^*$ &
  $-$0.101 & 0.994 & 0.944 \\
Bootstrap BCa &
  0.352 & 1.003 & 0.936$^*$ &
  0.452 & 1.002 & 0.933$^*$ &
  $-$0.101 & 0.996 & 0.938 \\
Bayesian bootstrap &
  0.352 & 0.982 & 0.942 &
  0.452 & 0.984 & 0.925$^*$ &
  $-$0.101 & 0.982 & 0.937 \\
\midrule
\multicolumn{10}{l}{\textit{Few Initiators}
  (truth: $F_K^1 = 0.349$,
  $F_K^0 = 0.455$,
  $\Psi = -0.106$)} \\
Stacked sandwich &
  0.354 & 1.000 & 0.940 &
  0.454 & 1.000 & 0.948 &
  $-$0.100 & 1.000 & 0.937 \\
Sandwich MOVER &
  -- & -- & -- &
  -- & -- & -- &
  $-$0.100 & 1.115 & 0.967$^*$ \\
Naive sandwich &
  0.354 & 1.009 & 0.944 &
  0.454 & 1.070 & 0.966$^*$ &
  $-$0.100 & 1.054 & 0.952 \\
Bootstrap &
  0.354 & 0.990 & 0.940 &
  0.454 & 1.001 & 0.942 &
  $-$0.100 & 0.996 & 0.940 \\
Bootstrap BCa &
  0.354 & 1.007 & 0.934$^*$ &
  0.454 & 1.003 & 0.942 &
  $-$0.100 & 0.999 & 0.928$^*$ \\
Bayesian bootstrap &
  0.354 & 0.971 & 0.936$^*$ &
  0.454 & 0.987 & 0.947 &
  $-$0.100 & 0.975 & 0.934$^*$ \\
\midrule
\multicolumn{10}{l}{\textit{Rare Outcome}
  (truth: $F_K^1 = 0.041$,
  $F_K^0 = 0.119$,
  $\Psi = -0.078$)} \\
Stacked sandwich &
  0.041 & 1.000 & 0.946 &
  0.117 & 1.000 & 0.944 &
  $-$0.076 & 1.000 & 0.927$^*$ \\
Sandwich MOVER &
  -- & -- & -- &
  -- & -- & -- &
  $-$0.076 & 1.243 & 0.973$^*$ \\
Naive sandwich &
  0.041 & 1.001 & 0.946 &
  0.117 & 1.042 & 0.953 &
  $-$0.076 & 1.038 & 0.932$^*$ \\
Bootstrap &
  0.041 & 0.952 & 0.929$^*$ &
  0.117 & 0.973 & 0.935$^*$ &
  $-$0.076 & 0.996 & 0.932$^*$ \\
Bootstrap BCa &
  0.041 & 1.013 & 0.934$^*$ &
  0.117 & 1.006 & 0.943 &
  $-$0.076 & 1.037 & 0.932$^*$ \\
Bayesian bootstrap &
  0.041 & 0.947 & 0.932$^*$ &
  0.117 & 0.954 & 0.933$^*$ &
  $-$0.076 & 0.976 & 0.929$^*$ \\
\bottomrule
\end{tabular}
\end{table}

In the ``Few Initiators'' scenario (Table~\ref{tab:sim_untrimmed}), the weights are less well-behaved due to subjects having a relatively low probability of initiating at $k=4$ among those who have not initiated by that time. With untrimmed weights, the mean bias of $\hat F_K^1$ remains small (mean estimate 0.351 versus truth 0.349), but its sampling distribution has a larger spread and is right-skewed, and for every method the standard errors implied by the intervals are about 5--16\% smaller than the empirical standard deviation of the estimates (not shown here due to space constraints). Consequently, all untrimmed intervals undercover $F_K^1$ (coverages ranging from 0.894–0.918), and all except the naive sandwich and MOVER undercover $\Psi$.

However, the relative performance among interval estimators broadly follows the same story as in the ``Many Initiators'' scenario. The stacked sandwich and bootstrap intervals are very close and both are narrower than the naive sandwich, which is conservative relative to them but still undercovers for $F_K^1$ (0.918). The Bayesian bootstrap is even narrower, and exhibits more severe undercoverage (0.894 for $F_K^1$ and 0.906 for $\Psi$). The bootstrap BCa interval was again similar to the bootstrap percentile interval. For $\Psi$, only the naive sandwich (0.942) and the sandwich MOVER interval (0.943) had coverage within two Monte Carlo standard deviations of 95\%, the latter with intervals about 8\% wider than the stacked Wald interval. Coverage for $F_K^0$ was close to nominal for all methods, with some over-coverage for the naive sandwich interval. In all, this shows that both the stacking and bootstrap methods---while correctly accounting for weight variability---may still have poor coverage in settings with fewer initiators.

Table~\ref{tab:sim_trimmed} shows that trimming in the ``Few Initiators'' scenario improves coverage for $F_K^1$ and $\Psi$. After trimming, the stacked sandwich and bootstrap intervals were within Monte Carlo error of nominal coverage for all three quantities, while the BCa and Bayesian bootstrap intervals still slightly undercovered for $F_K^1$ and $\Psi$ (0.928--0.936), and the sandwich MOVER interval was conservative for $\Psi$ (0.967). It should be noted that the improved coverage for the stacked sandwich and bootstrap intervals comes at the cost of some increased bias due to the trimming. We also see that, because there are few \textit{initiators}, the interval estimators for $F_K^0$ retain close to nominal coverage---it is really the estimators for $F_K^1$ and $\Psi$ that suffer. Importantly, while trimming changes absolute performance across all methods, \textit{relative} performance among estimators seen among untrimmed estimators in this scenario holds.

We now discuss the performance of these methods without trimming in the ``Rare Outcome'' scenario (Table~\ref{tab:sim_untrimmed}). Notice that coverage of $\Psi$ is more than two Monte Carlo standard deviations away from 0.95 for \textit{all} methods---with MOVER overcovering and the remaining methods undercovering. Again, interval estimation for proportions and their differences is an old problem in statistics and this is foreseeable. Notice in Table~\ref{tab:sim_trimmed} that trimming does not alleviate the situation---the problem of rare outcomes is distinct from rare treatment initiation. In this setting, no method can perform ideally for $\Psi$. Insofar as overcoverage is preferable to undercoverage, the sandwich MOVER method is the best option---but note that its intervals are 23\% wider relative to the stacked sandwich estimator. Another important takeaway here is that the bootstrap BCa interval does not improve coverage for $\Psi$.

A key finding we demonstrated across these scenarios is that the stacked sandwich estimator performs at least as well as the bootstrap at a fraction of the computational cost. In the ``Many Initiators'' and ``Few Initiators'' scenarios, it yields widths essentially equal to those of the bootstrap (relative widths 0.99--1.01) and similar coverage; with a rare outcome, its intervals for $F_K^1$ and $F_K^0$ cover better than the bootstrap intervals. Another key finding is that the Bayesian bootstrap, while less prone to convergence problems and less computationally expensive, may exhibit poorer coverage in finite samples. This was true especially in untrimmed analyses with few initiators. We also show that in the ``Few Initiators'' scenario, all methods using untrimmed weights---including the stacked sandwich---undercover for $F_K^1$, and most also undercover for $\Psi$, even if they are consistent with each other; coverage for $F_K^0$ remains close to nominal. These are essentially settings that have near violations of sequential positivity, leading to extreme weights, and so this behavior makes intuitive sense. With a rare outcome, the Wald and bootstrap intervals for the difference $\Psi$ undercover with or without trimming, because their widths depend on the estimated cumulative incidences. The sandwich MOVER interval is the only one we studied with at least nominal coverage; in the other scenarios its coverage was at or somewhat above nominal. This indicates that MOVER may be preferable in settings with rare outcomes in terms of coverage, even if producing a wider interval on average. 

Finally, even with 1,000 bootstrap iterations, the BCa interval did not improve on the percentile bootstrap in any scenario for $\Psi$. Calculation of the BCa interval requires a post-hoc jackknife procedure to estimate the BCa interval's acceleration parameter, for which we used the grouped jackknife of \citet{efron2020automatic} with subjects randomly divided into 50 groups and the acceleration averaged over 5 such divisions. It is possible that other jackknife settings may improve performance. It is also possible that much more than 1,000 bootstrap iterations may be required before BCa offers improvements. For example, \citet{efron1987better} recommends doubling the usual number of bootstrap iterations when using BCa. But this is prohibitive in realistic implementations. Due to computational constraints, CCW analyses are often done with far fewer than the 1,000 iterations used here. Thus we kept the methods restricted to what would be implemented in practice and yet yield a fair comparison.

\section{Effects of Loop-Diuretic Initiation Strategies on Mortality}

Older adults initiate gabapentinoids for a variety of on- and off-label uses, including pain management and management of behavioral and psychiatric symptoms. Gabapentinoids may lead to side effects such as peripheral edema, which itself may be managed with LDs. Prior research has shown that LD use is associated with hypotension, dizziness and electrolyte imbalances, and elevated fall risk \citep{sica2004diuretic,devries2018fall}. Such adverse events---especially falls---can lead to increased risk of mortality. This risk is heightened among nursing home (NH) residents who are especially frail \citep{yuan2021physical,moore2014patterns,zazzara2021adverse}. 

To assess the effect of LD initiation among older adult gabapentinoid users in NHs, we used a Medicare insurance claims data set aggregated from the Medicare Beneficiary Summary File (for data on enrollment, demographics, chronic conditions, and death dates), the Part B file (for outpatient and ED visits with associated diagnoses), and the Part D file (for drug claims). We used the Medicare Provider Analysis and Review file (MedPAR) for inpatient healthcare utilization and diagnoses. The Medicare data were linked to Minimum Data Set (MDS) clinical assessments, which are required to be conducted regularly for residents of Medicare-certified NHs.

We constructed a cohort of $n=23,537$ fee-for-service Medicare beneficiaries over age 66 who initiated gabapentinoids during a NH stay between March 30, 2016 and September 30, 2022, and who had no history of gabapentinoids or loop diuretics in the prior 180 days. The date of initiation was time-zero. At this time, we recorded time-fixed patient characteristics such as sex, race, and age. In a look-back window of up to one year prior to time zero, we created flags for a history of antidepressant serotonin-norepinephrine reuptake inhibitors (SNRIs), selective serotonin reuptake inhibitors (SSRIs), benzodiazepines, and muscle relaxants. Across all pre-index claims, we also recorded the presence/absence of a diagnosis of Alzheimer's disease and related dementias (ADRD), diabetes, anxiety, or bipolar and depressive-related disorders. We also include the Cognitive Function Scale (CFS), a measure of cognitive function ranging from 1 (no cognitive impairment) to 4 (severe impairment). These are all included as baseline covariates in $L_{i0}$. CFS is time-updated across follow-up and so is considered a time-varying covariate in $L_{ik}$ for intervals $k\geq 1$.

Our follow-up period of interest is one year, which we partitioned into $K=52$ weekly intervals. With our sample size, the total number of rows in the long person-time data set was about 750,000. In this setting, $A_k=1$ indicates initiation of LD by week $k$. Because LD was not initiated concurrently with gabapentinoids at time-zero, we estimated the effect of LD initiation within a grace period of $g=12$ weeks. This corresponds to strategy $s=1$. We compared this to a strategy $s=0$ in which LD initiation was prohibited within the 12-week grace period. The outcome of interest, death, is recorded as a weekly monotone indicator, $Y_{ik}$, for each subject. 

There were several non-administrative natural censoring events, including disenrollment from Medicare, entry into a hospice, or end of a drug-observable nursing-home episode \citep{Harris}. Censoring occurred administratively at the end of the data cut at September 30, 2022. Thus, $C_{ik}=1$ at the earliest of these events for a censored subject. 

\begin{figure}[h!]
  \centering
  \includegraphics[width=\textwidth]{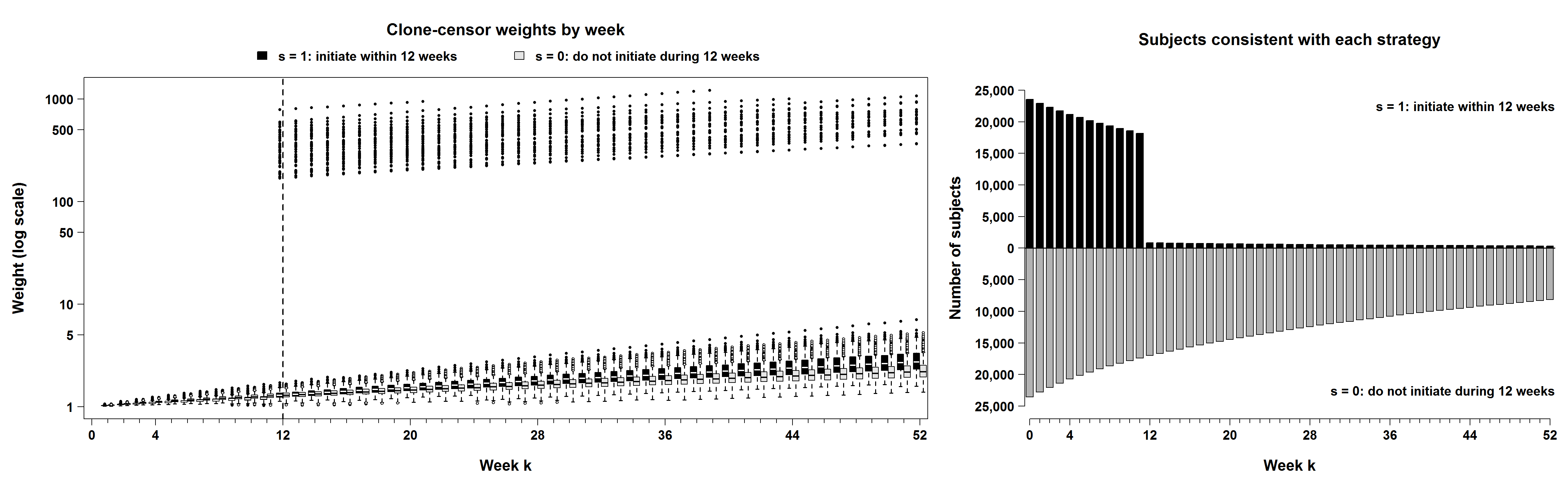}
  \caption{Left: boxplot showing weights associated with each clone, by week, under each strategy. Right:
  number of subjects consistent with each strategy, uncensored and at risk,
  by week.}
  \label{fig:weights}
\end{figure}

The right panel of Figure \ref{fig:weights} shows a count of patients who are uncensored and consistent with each of the two strategies over the 52-week follow-up. We see that at baseline all subjects are consistent with both strategies. The numbers decline as patients are naturally censored over time. They also decline for $s=0$ as patients initiate LD within the grace period, thereby deviating from strategy $s=0$. 

Similarly, there is a steep drop in the count for $s=1$. This is because this strategy demands that subjects who have not yet initiated LD initiate at week 12. Because very few subjects initiate in a single week, the number of subjects consistent with the strategy drops from about 18,000 to about 800 subjects at week 12 and thereafter. Consequently, we can expect estimation of the cumulative incidence under strategy $s=1$ to be highly uncertain, as in our ``Few Initiators'' simulation setting.

We conducted CCW with three different regression model specifications. First, we ran a specification in which interval $k$ is included as a second-order polynomial (denoted in figures as ``poly(k, 2)'') in the censoring, treatment initiation, and outcome models. Second, we ran a specification in which each interval $k$ had its own baseline time effect in all three models, achieved by including $K-1$ week dummies. In figures, this is denoted as ``Dummies''. These two models used untrimmed weights. We therefore also fit a version of the ``poly(k, 2)'' model where weights were trimmed aggressively at $\tau=10$. This is to get an extreme-case sense of the effect with maximal trimming. The left panel of Figure \ref{fig:weights} shows the distribution of the estimated weights over time for both strategies via boxplots. We can see that under $s=1$ there are many outliers around a weight of about 400. These are the weights for the subjects who initiated at week 12. These are very rare subjects, as shown on the right panel, and so they get a very large weight at subsequent times. Trimming at $\tau=10$ reduces these week-12 initiators' weights to 10. For flexibility, all three specifications used outcome models in which the strategy indicator $s$ is interacted with the time effects (either polynomial or dummy). That is, the outcome models are saturated in $s$.

\begin{figure}[h!]
  \centering
  \includegraphics[width=\textwidth]{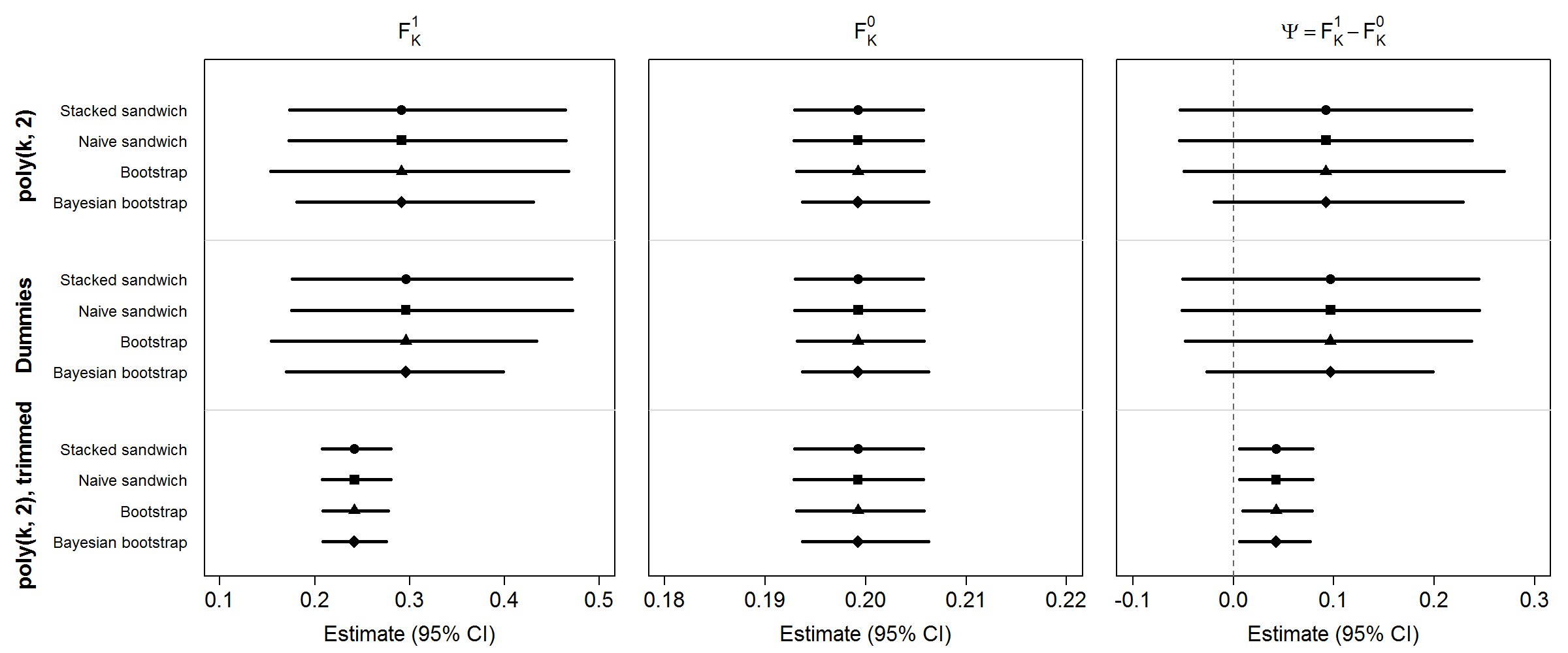}
  \caption{Point estimates and 95\% confidence intervals for the cumulative
  incidence by the end of follow-up under each strategy, $F_K^1$ and
  $F_K^0$, and their difference $\Psi = F_K^1 - F_K^0$, from the stacked
  sandwich, naive sandwich, bootstrap and Bayesian bootstrap. Rows are
  grouped by the specification of time in the MSM: a quadratic polynomial
  in $k$, interval-specific indicators (dummies), and a quadratic
  polynomial with weights trimmed at 10. Each panel has its own horizontal
  axis; the dashed line in the right panel marks $\Psi = 0$.}
  \label{fig:estimtes}
\end{figure}

Figure \ref{fig:estimtes} displays the estimates. With untrimmed weights, both the polynomial and week-dummy approaches estimate an adjusted cumulative incidence of death by one year after gabapentinoid initiation to be about 30\% ($\hat F^1_{52}=0.30$) under LD initiation within 12 weeks. Under no LD initiation for 12 weeks, the estimated adjusted cumulative incidence of death $\hat F^0_{52}$ is about $20\%$, leading to an estimated difference $\hat \Psi$ of about $10\%$. The lower endpoint of the 95\% interval for $\Psi$ was about $-5\%$ across methods. The upper endpoint was about $25\%$. All interval estimates were quite similar across the board. We see that the 95\% confidence intervals are much wider for $F^1_{52}$ relative to $F^0_{52}$ and this is expected since relatively few subjects are consistent with strategy $s=1$ after the end of the grace period.

Both the nonparametric bootstrap and Bayesian bootstrap used the percentile method with 300 iterations, as 2.5th and 97.5th percentiles had stabilized by that point. Since mortality over the follow-up was prevalent and bootstrap distributions looked decently symmetric, we did not use MOVER and BCa intervals. The Bayesian bootstrap interval estimate is the narrowest interval, consistent with simulation results. However, as we saw in simulations, this may not be preferable, because the estimator (i.e., the procedure itself) may not have nominal 95\% coverage in repeated finite samples. The bootstrap and the stacked sandwich intervals were quite similar but had different computational costs. Even after parallelizing across 15 cores, on a server with 1.5 terabytes of RAM, it took just over 3.5 hours to run 300 bootstrap iterations for the ``Dummies'' model. In contrast, the stacked sandwich estimate, which also accounts for weight variability, took about 10 minutes to compute.

We see in Figure \ref{fig:estimtes} that the trimmed analysis drastically reduces interval widths for $F^1_{52}$ and, therefore, $\Psi$ by truncating the week-12 initiators' weights to 10. With this approach, the 95\% interval estimate for $\Psi$ now excludes zero. However, we are hesitant to conclude a statistically significant effect at the $.05$ level because the trimming threshold of 10 reduces all weights from week 12 initiations, which likely compromises accuracy. That is, it is a more precise interval around an estimate that is probably less accurate.

\section{Discussion}

Bootstrapping is a useful method for computing confidence intervals that account for sampling variability in multi-stage estimation procedures like CCW. When computation is cheap, outcomes are prevalent, and samples are large enough to avoid convergence issues, it remains a go-to approach given the wide availability of standard bootstrapping software. However, sandwich Wald intervals for differences in cumulative incidence based on the stacked sandwich estimator performed similarly across settings and therefore are an attractive alternative. Our simulation settings also show that Wald intervals for cumulative incidence differences based on the naive sandwich variance estimator also provide coverage at least as high as the stacked sandwich, at the cost of larger width. Thus, it can be a useful option if the stacked sandwich estimator cannot be computed---e.g., perhaps because the required differentiation cannot be feasibly done either analytically or numerically. However, this comes at the cost of a wider (on average) interval. We note that one shortcoming of both naive and stacked Wald intervals for the cumulative incidence difference is that, if the point estimate is near the bounds of $-1$ and $1$, the intervals endpoints may exceed these bounds.

We also show that in settings with few initiators, the main impediment to intervals with nominal coverage is a failure to regularize weights. Trimming largely restored nominal coverage for the stacked sandwich and bootstrap, at the cost of a small bias in this setting. However, this is of course sensitive to choice of trimming thresholds, which are made in ad-hoc ways in practice. It is sensible to report results across several trimming thresholds, including some extreme thresholds as we did in our LD analysis. 

In cases where outcomes are rare, we found that all methods except MOVER suffer when estimating $\Psi$. This makes it an attractive choice with rare outcomes if we value interval estimators with some guaranteed coverage rate, even if in a given study that interval may be much wider than competing interval estimators we studied. We view this as simply an irreducible cost of dealing with rare outcomes. We saw that both the bootstrap and the Bayesian bootstrap were also prone to this issue. In fact, this is a known failure point for bootstraps \citep{WANG20132699} but is under-recognized in practice. 

Throughout, while we explored the use of trimmed weights, we did not explore stabilized weighting. This is because stabilized weighting, as it is usually done in settings without cloning, cannot be applied in a straightforward way to the types of initiation strategies explored here \citep{cain2010when}. We also dealt with a terminal event (death) that is not precluded by any other competing follow-up events. If non-terminal events are analyzed, the MSM must incorporate cause-specific hazards of both the non-terminal event of interest and the competing event \citep{Young2020CausalFramework}. Both sets of hazards must be estimated and included in the sandwich stack. We provide a sketch of this extension in Appendix \ref{app:competing}.

\section*{Acknowledgements}
This work was partially funded by the Patient-Centered Outcomes Research Institute (PCORI) contract ME-2023C1-31348. This research was supported in full by the National Institute on Aging of the National Institutes of Health under award number RF1AG089541 totaling \$2,238,104 (100\% financed from federal sources). The content is solely the responsibility of the authors and does not necessarily represent the official views of the National Institutes of Health.

\newpage
\bibliographystyle{plainnat}
\bibliography{references}

@article{Brown2001,
author = {Lawrence D. Brown and T. Tony Cai and Anirban DasGupta},
title = {{Interval Estimation for a Binomial Proportion}},
volume = {16},
journal = {Statistical Science},
number = {2},
publisher = {Institute of Mathematical Statistics},
pages = {101 -- 133},
year = {2001},
doi = {10.1214/ss/1009213286},
URL = {https://doi.org/10.1214/ss/1009213286}
}

@inproceedings{ispe2026abstract1847210,
  author    = {Wang, Jeanny and Wiener, Catherine and Her, Qoua and Lund, Jennifer and Zivich, Paul},
  title     = {Computational improvements for clone-censor-weighting applications},
  booktitle = {International Society for Pharmacoepidemiology (ISPE)},
  year      = {2026},
  address   = {Milan, Italy},
  note      = {Abstract 2A-01}
}

@article{gaber2024demystifying,
  author  = {Gaber, Charles E. and Ghazarian, Armen A. and
             Strassle, Paula D. and Ribeiro, Tatiane B. and
             Salas, Maribel and Maringe, Camille and
             Garcia-Albeniz, Xabier and Wyss, Richard and
             Du, Wei and Lund, Jennifer L.},
  title   = {De-Mystifying the Clone-Censor-Weight Method for Causal
             Research Using Observational Data: A Primer for Cancer
             Researchers},
  journal = {Cancer Medicine},
  year    = {2024},
  volume  = {13},
  number  = {23},
  pages   = {e70461},
  doi     = {10.1002/cam4.70461}
}

@article{Limozin2025,
author = {Juliette M Limozin and Shaun R Seaman and Li Su},
title ={Inference procedures in sequential trial emulation with survival outcomes: Comparing confidence intervals based on the sandwich variance estimator, bootstrap and jackknife},

journal = {Statistical Methods in Medical Research},
volume = {34},
number = {10},
pages = {2011-2033},
year = {2025},
doi = {10.1177/09622802251356594},
    note ={PMID: 40631395}
}

@article{hernan2016specifying,
  author  = {Hern{\'a}n, Miguel A. and Sauer, Brian C. and
             Hern{\'a}ndez-D{\'i}az, Sonia and Platt, Robert and
             Shrier, Ian},
  title   = {Specifying a target trial prevents immortal time bias and
             other self-inflicted injuries in observational analyses},
  journal = {Journal of Clinical Epidemiology},
  year    = {2016},
  volume  = {79},
  pages   = {70--75},
  doi     = {10.1016/j.jclinepi.2016.04.014}
}

@article{WANG20132699,
title = {A note on bootstrap confidence intervals for proportions},
journal = {Statistics \& Probability Letters},
volume = {83},
number = {12},
pages = {2699-2702},
year = {2013},
issn = {0167-7152},
doi = {https://doi.org/10.1016/j.spl.2013.09.005},
author = {Weizhen Wang}
}

@article{Stefanski2002,
 author = {Leonard A. Stefanski and Dennis D. Boos},
 journal = {The American Statistician},
 number = {1},
 pages = {29--38},
 title = {The Calculus of M-Estimation},
 volume = {56},
 year = {2002},
 doi = {10.1198/000313002753631330}
}

@article{Ross2024,
    author = {Ross, Rachael K and Zivich, Paul N and Stringer, Jeffrey S A and Cole, Stephen R},
    title = {M-estimation for common epidemiological measures: introduction and applied examples},
    journal = {International Journal of Epidemiology},
    volume = {53},
    number = {2},
    pages = {dyae030},
    year = {2024},
    month = {04},
    doi = {10.1093/ije/dyae030}
}

@misc{zivich2026pooled,
  author        = {Zivich, Paul N. and Cole, Stephen R. and
                   Shook-Sa, Bonnie E. and DeMonte, Justin B. and
                   Edwards, Jessie K.},
  title         = {Estimating equations for causal survival analysis
                   with pooled logistic regression},
  year          = {2026},
  howpublished  = {arXiv preprint arXiv:2504.13291v3},
  eprint        = {2504.13291},
  archivePrefix = {arXiv},
  primaryClass  = {stat.ME},
  note          = {Version 3, 27 August 2026}
}

@misc{websterclark2024complex,
  author        = {Webster-Clark, Michael and Li, Yi and
                   Dell'Aniello, Sophie and Platt, Robert W.},
  title         = {The Complex Estimand of Clone-Censor-Weighting When
                   Studying Treatment Initiation Windows},
  year          = {2024},
  howpublished  = {arXiv preprint arXiv:2404.15073},
  eprint        = {2404.15073},
  archivePrefix = {arXiv},
  primaryClass  = {stat.ME}
}

@article{Young2020CausalFramework,
  author  = {Young, Jessica G. and Stensrud, Mats J. and
             Tchetgen Tchetgen, Eric J. and Hern{\'a}n, Miguel A.},
  title   = {A Causal Framework for Classical Statistical Estimands
             in Failure-Time Settings with Competing Events},
  journal = {Statistics in Medicine},
  year    = {2020},
  volume  = {39},
  number  = {8},
  pages   = {1199--1236},
  doi     = {10.1002/sim.8471},
  url     = {https://doi.org/10.1002/sim.8471}
}

@article{rubin1981bayesian,
  author  = {Rubin, Donald B.},
  title   = {The {Bayesian} Bootstrap},
  journal = {The Annals of Statistics},
  year    = {1981},
  volume  = {9},
  number  = {1},
  pages   = {130--134},
  doi     = {10.1214/aos/1176345338}
}

@article{efron1979bootstrap,
  author  = {Efron, Bradley},
  title   = {Bootstrap Methods: Another Look at the Jackknife},
  journal = {The Annals of Statistics},
  year    = {1979},
  volume  = {7},
  number  = {1},
  pages   = {1--26},
  doi     = {10.1214/aos/1176344552}
}

@article{efron1987better,
  author  = {Efron, Bradley},
  title   = {Better Bootstrap Confidence Intervals},
  journal = {Journal of the American Statistical Association},
  year    = {1987},
  volume  = {82},
  number  = {397},
  pages   = {171--185},
  doi     = {10.1080/01621459.1987.10478410}
}

@article{newcombe1998interval,
  author  = {Newcombe, Robert G.},
  title   = {Interval Estimation for the Difference Between Independent
             Proportions: Comparison of Eleven Methods},
  journal = {Statistics in Medicine},
  year    = {1998},
  volume  = {17},
  number  = {8},
  pages   = {873--890},
  doi     = {10.1002/(SICI)1097-0258(19980430)17:8$<$873::AID-SIM779$>$3.0.CO;2-I}
}

@article{zou2008construction,
  author  = {Zou, G. Y. and Donner, Allan},
  title   = {Construction of Confidence Limits About Effect Measures:
             A General Approach},
  journal = {Statistics in Medicine},
  year    = {2008},
  volume  = {27},
  number  = {10},
  pages   = {1693--1702},
  doi     = {10.1002/sim.3095}
}

@article{tang2022mover,
  author  = {Tang, Yongqiang},
  title   = {{MOVER} Confidence Intervals for a Difference or Ratio Effect
             Parameter under Stratified Sampling},
  journal = {Statistics in Medicine},
  year    = {2022},
  volume  = {41},
  number  = {1},
  pages   = {194--207},
  doi     = {10.1002/sim.9230}
}

@book{boos2013essential,
  author    = {Boos, Dennis D. and Stefanski, Leonard A.},
  title     = {Essential Statistical Inference: Theory and Methods},
  series    = {Springer Texts in Statistics},
  publisher = {Springer},
  address   = {New York},
  year      = {2013},
  doi       = {10.1007/978-1-4614-4818-1}
}

@techreport{lancaster2006note,
  author      = {Lancaster, Tony},
  title       = {A Note on Bootstraps and Robustness},
  institution = {Centre for Microdata Methods and Practice (cemmap),
                 Institute for Fiscal Studies},
  type        = {cemmap Working Paper},
  number      = {CWP04/06},
  year        = {2006},
  doi         = {10.1920/wp.cem.2006.0406}
}

@article{lunceford2004stratification,
  author  = {Lunceford, Jared K. and Davidian, Marie},
  title   = {Stratification and weighting via the propensity score in
             estimation of causal treatment effects: a comparative
             study},
  journal = {Statistics in Medicine},
  year    = {2004},
  volume  = {23},
  number  = {19},
  pages   = {2937--2960},
  doi     = {10.1002/sim.1903}
}

@article{Hernan2018TreatmentDuration,
  author  = {Hern{\'a}n, Miguel A.},
  title   = {How to Estimate the Effect of Treatment Duration on
             Survival Outcomes Using Observational Data},
  journal = {BMJ},
  year    = {2018},
  volume  = {360},
  pages   = {k182},
  doi     = {10.1136/bmj.k182},
  url     = {https://doi.org/10.1136/bmj.k182}
}

@article{cain2010when,
  author  = {Cain, Lauren E. and Robins, James M. and Lanoy, Emilie and
             Logan, Roger and Costagliola, Dominique and
             Hern{\'a}n, Miguel A.},
  title   = {When to Start Treatment? {A} Systematic Approach to the
             Comparison of Dynamic Regimes Using Observational Data},
  journal = {The International Journal of Biostatistics},
  year    = {2010},
  volume  = {6},
  number  = {2},
  pages   = {Article 18},
  doi     = {10.2202/1557-4679.1212}
}

@article{neugebauer2012dynamic,
  title   = {Dynamic marginal structural modeling to evaluate the 
             comparative effectiveness of more or less aggressive 
             treatment intensification strategies in adults with 
             type 2 diabetes},
  author  = {Neugebauer, Romain and Fireman, Bruce and Roy, Jason A. 
             and O'Connor, Patrick J. and Selby, Joe V.},
  journal = {Pharmacoepidemiology and Drug Safety},
  year    = {2012},
  volume  = {21},
  number  = {S2},
  pages   = {99--113},
  doi     = {10.1002/pds.3253}
}

@article{hernan2000marginal,
  author  = {Hern{\'a}n, Miguel A. and Brumback, Babette and
             Robins, James M.},
  title   = {Marginal Structural Models to Estimate the Causal Effect
             of Zidovudine on the Survival of {HIV}-Positive Men},
  journal = {Epidemiology},
  year    = {2000},
  volume  = {11},
  number  = {5},
  pages   = {561--570},
  doi     = {10.1097/00001648-200009000-00012}
}

@article{sica2004diuretic,
  author  = {Sica, Domenic A.},
  title   = {Diuretic-related side effects: development and treatment},
  journal = {The Journal of Clinical Hypertension},
  year    = {2004},
  volume  = {6},
  number  = {9},
  pages   = {532--540},
  doi     = {10.1111/j.1524-6175.2004.03789.x}
}

@article{devries2018fall,
  author  = {de Vries, Max and Seppala, Lotta J. and Daams, Joost G. and
             van de Glind, Esther M. M. and Masud, Tahir and
             van der Velde, Nathalie and
             {EUGMS Task and Finish Group on Fall-Risk-Increasing Drugs}},
  title   = {Fall-Risk-Increasing Drugs: A Systematic Review and
             Meta-Analysis: {I}. Cardiovascular Drugs},
  journal = {Journal of the American Medical Directors Association},
  year    = {2018},
  volume  = {19},
  number  = {4},
  pages   = {371.e1--371.e9},
  doi     = {10.1016/j.jamda.2017.12.013}
}

@article{yuan2021physical,
  author  = {Yuan, Yiyang and Lapane, Kate L. and Tjia, Jennifer and
             Baek, Jonggyu and Liu, Shao-Hsien and Ulbricht, Christine M.},
  title   = {Physical Frailty and Cognitive Impairment in Older Adults in
             {United States} Nursing Homes},
  journal = {Dementia and Geriatric Cognitive Disorders},
  year    = {2021},
  volume  = {50},
  number  = {1},
  pages   = {60--67},
  doi     = {10.1159/000515140}
}

@article{moore2014patterns,
  author  = {Moore, K. L. and Boscardin, W. J. and
             Steinman, M. A. and Schwartz, J. B.},
  title   = {Patterns of chronic co-morbid medical conditions in older
             residents of {U.S.} nursing homes: differences between the
             sexes and across the agespan},
  journal = {The Journal of Nutrition, Health \& Aging},
  year    = {2014},
  volume  = {18},
  number  = {4},
  pages   = {429--436},
  doi     = {10.1007/s12603-014-0001-y}
}

@article{zazzara2021adverse,
  author  = {Zazzara, Maria Beatrice and Palmer, Katie and
             Vetrano, Davide Liborio and Carf{\`\i}, Angelo and
             Onder, Graziano},
  title   = {Adverse drug reactions in older adults: a narrative review
             of the literature},
  journal = {European Geriatric Medicine},
  year    = {2021},
  volume  = {12},
  number  = {3},
  pages   = {463--473},
  doi     = {10.1007/s41999-021-00481-9}
}

@article{Harris,
    author = {Harris, Daniel A and D’Amico, Adam and Mehta, Hemalkumar B and Daiello, Lori A and Berry, Sarah D and Leonard, Charles E and Hsu, Yu-Chia and Kiel, Douglas and Hayes, Kaleen N and Riester, Melissa and Roberts, Jimmie E and Reich, Laura and Free, Peyton and Zullo, Andrew R},
    title = {Identifying observable medication use time in administrative databases: a tutorial using nursing home residents},
    journal = {American Journal of Epidemiology},
    volume = {195},
    number = {2},
    pages = {587-595},
    year = {2026},
    month = {02},
    doi = {10.1093/aje/kwaf227}
}

@article{efron2020automatic,
  author  = {Efron, Bradley and Narasimhan, Balasubramanian},
  title   = {The Automatic Construction of Bootstrap Confidence Intervals},
  journal = {Journal of Computational and Graphical Statistics},
  year    = {2020},
  volume  = {29},
  number  = {3},
  pages   = {608--619},
  doi     = {10.1080/10618600.2020.1714633}
}

\newpage
\appendix
\counterwithin{equation}{section}

\section{Computation of Sandwich Meat and Bread}\label{app:first}

This appendix gives closed-form expressions for the meat $\hat{\mathbb{B}}$ and the bread $\hat{\mathbb{A}}$ of Section~\ref{sec:sandwich} under the pooled logistic regression models described in the main text. Throughout, quantities with a hat are evaluated at $\hat{\omega}$: $\hat{\pi}_{ik} = \pi_{ik}(\hat{\gamma})$, $\hat{\eta}_{ik} = \eta_{ik}(\hat{\alpha})$, $\hat{\mu}_k^{s} = \mu_k^{s}(\hat{\beta})$ and $\hat{W}_{ik}^{s} = W_{ik}^{s}(\hat{\gamma}, \hat{\alpha})$. The meat requires only each subject's three estimating functions evaluated at
$\hat{\omega}$,
\begin{align*}
  m_i^{A}(\hat{\gamma}) &= \sum_{k=1}^{K} R_{ik}^{A} X_{ik}^{A}
  \left( A_{ik} - \hat{\pi}_{ik} \right), \\
  m_i^{C}(\hat{\alpha}) &= \sum_{k=1}^{K} R_{ik}^{C} X_{ik}^{C}
  \left( C_{ik} - \hat{\eta}_{ik} \right), \\
  m_i^{Y}(\hat{\beta}, \hat{\gamma}, \hat{\alpha}) &=
  \sum_{s \in \{0, 1\}} \sum_{k=1}^{K} \left( 1 - Y_{i,k-1} \right)
  \hat{W}_{ik}^{s} V(k, s) \left( Y_{ik} - \hat{\mu}_k^{s} \right),
\end{align*}
which are stacked into $\psi_i(\hat{\omega}) = \left( m_i^{A}(\hat{\gamma})^\top, m_i^{C}(\hat{\alpha})^\top, m_i^{Y}(\hat{\beta}, \hat{\gamma}, \hat{\alpha})^\top \right)^\top$. The meat
is the average of their outer products,
\begin{equation*}
  \hat{\mathbb{B}} = \frac{1}{n} \sum_{i=1}^{n}
  \psi_i(\hat{\omega}) \psi_i(\hat{\omega})^\top.
\end{equation*}
The outer product is formed per subject, after summing over intervals and over both strategies. This accounts for the dependence among a subject's person-intervals, and between the subject's two clones, which are formed from the same data. The off-diagonal blocks of $\hat{\mathbb{B}}$, such as
$\frac{1}{n} \sum_{i} m_i^{A}(\hat{\gamma})
m_i^{Y}(\hat{\beta}, \hat{\gamma}, \hat{\alpha})^\top$, capture the correlation between the weight models' and the MSM's estimating functions. Now we will move to the bread. Because $m_i^{A}$ depends only on $\gamma$ and $m_i^{C}$ only on $\alpha$, the bread is block lower triangular. With rows and columns ordered as
$(\gamma, \alpha, \beta)$,
\begin{equation*}
  \hat{\mathbb{A}} =
  \begin{pmatrix}
    \hat{\mathbb{A}}_{\gamma\gamma} & 0 & 0 \\
    0 & \hat{\mathbb{A}}_{\alpha\alpha} & 0 \\
    \hat{\mathbb{A}}_{\beta\gamma} & \hat{\mathbb{A}}_{\beta\alpha}
    & \hat{\mathbb{A}}_{\beta\beta}
  \end{pmatrix}.
\end{equation*}
The three rows correspond to the three estimating functions and the three columns correspond to the three parameter vectors. Each non-zero block is minus the partial derivative of the average estimating function corresponding to that row with respect to the parameter vector corresponding to that column. For example, $\hat{\mathbb{A}}_{\beta\gamma} = \frac{1}{n} \sum_i-\partial m_i^{Y} / \partial \gamma^\top$ is the $q \times d_A$ block evaluated at $\hat{\omega}$.

We will work on the diagonal and off-diagonal blocks now, starting with the former. To do so we'll use the intermediate result that for a logistic model with arbitrary design vector $x$, $\partial \operatorname{expit}(x^\top \theta) / \partial \theta^\top = \operatorname{expit}(x^\top \theta) \{1 - \operatorname{expit}(x^\top \theta)\} x^\top$. Differentiating each estimating function with respect to its own parameter gives the information matrices of the three logistic regressions,
\begin{align*}
  \hat{\mathbb{A}}_{\gamma\gamma} &= \frac{1}{n} \sum_{i=1}^{n}
  \sum_{k=1}^{K} R_{ik}^{A} \hat{\pi}_{ik} (1 - \hat{\pi}_{ik})
  X_{ik}^{A} X_{ik}^{A\top}, \\
  \hat{\mathbb{A}}_{\alpha\alpha} &= \frac{1}{n} \sum_{i=1}^{n}
  \sum_{k=1}^{K} R_{ik}^{C} \hat{\eta}_{ik} (1 - \hat{\eta}_{ik})
  X_{ik}^{C} X_{ik}^{C\top}, \\
  \hat{\mathbb{A}}_{\beta\beta} &= \frac{1}{n} \sum_{i=1}^{n}
  \sum_{s \in \{0, 1\}} \sum_{k=1}^{K} \left( 1 - Y_{i,k-1} \right)
  \hat{W}_{ik}^{s} \hat{\mu}_k^{s} (1 - \hat{\mu}_k^{s})
  V(k, s) V(k, s)^\top.
\end{align*}

For the off-diagonal blocks, the outcome estimating function depends on $\gamma$ and $\alpha$ only through the weights~\eqref{eq:W3}. So we first compute the partial derivatives of the weights, which will be required intermediate results. Since the weights involve a cumulative product, it's easier to differentiate on a log scale, which converts this product to a sum. Therefore, taking logs of the weight and differentiating each factor of its denominator gives
\begin{equation*}
  \frac{\partial W_{ik}^{s}}{\partial \gamma} = W_{ik}^{s} \, G_{ik}^{A, s},
  \qquad
  \frac{\partial W_{ik}^{s}}{\partial \alpha} = W_{ik}^{s} \, G_{ik}^{C},
\end{equation*}
where $G_{ik}^{A, s}$ and $G_{ik}^{C}$ are the $d_A \times 1$ and $d_C \times 1$ partial derivative vectors of the \textit{log} weights with respect to $\gamma$ and $\alpha$, respectively. These derivatives have closed-form expressions as running sums over the subject's intervals up to $k$,
\begin{equation*}
  G_{ik}^{A, s} = \sum_{j=1}^{k} \rho_{ij}^{s} X_{ij}^{A},
  \qquad
  G_{ik}^{C} = \sum_{j=1}^{k} \eta_{ij} X_{ij}^{C},
  \qquad
  \rho_{ij}^{s} =
  \begin{cases}
    \pi_{ij} - 1 & \text{if } p_{ij}^{s} = \pi_{ij}, \\
    \pi_{ij} & \text{if } p_{ij}^{s} = 1 - \pi_{ij}, \\
    0 & \text{if } p_{ij}^{s} = 1.
  \end{cases}
\end{equation*}
These follow from $-\partial \log \pi_{ij} / \partial \gamma = (\pi_{ij} - 1) X_{ij}^{A}$, $-\partial \log (1 - \pi_{ij}) / \partial \gamma = \pi_{ij} X_{ij}^{A}$ and $-\partial \log (1 - \eta_{ij}) / \partial \alpha = \eta_{ij} X_{ij}^{C}$. The piecewise-defined quantity $\rho_{ij}^s$ arises since $p_{ij}^s$ depends on which treatment level is consistent with strategy $s$ (see examples under the treatment model definition in Section \ref{sec:model}).

Only intervals in which the strategy restricts treatment contribute to $G_{ik}^{A, s}$. For strategy $s = 1$, this is the single interval $j = g$ for subjects who had not initiated before $g$, so $G_{ik}^{A, 1} = (\pi_{ig} - 1) X_{ig}^{A}$ for those subjects at $k \ge g$, and $G_{ik}^{A, 1} = 0$ otherwise. For strategy $s = 0$, $G_{ik}^{A, 0} = \sum_{j=1}^{\min(k, g)} \pi_{ij} X_{ij}^{A}$.

Since $\mu_k^{s}(\beta)$ does not depend on $\gamma$ or $\alpha$, the cross blocks are
\begin{align*}
  \hat{\mathbb{A}}_{\beta\gamma} &= -\frac{1}{n} \sum_{i=1}^{n}
  \sum_{s \in \{0, 1\}} \sum_{k=1}^{K} \left( 1 - Y_{i,k-1} \right)
  \hat{W}_{ik}^{s} V(k, s) \left( Y_{ik} - \hat{\mu}_k^{s} \right)
  \hat{G}_{ik}^{A, s\top}, \\
  \hat{\mathbb{A}}_{\beta\alpha} &= -\frac{1}{n} \sum_{i=1}^{n}
  \sum_{s \in \{0, 1\}} \sum_{k=1}^{K} \left( 1 - Y_{i,k-1} \right)
  \hat{W}_{ik}^{s} V(k, s) \left( Y_{ik} - \hat{\mu}_k^{s} \right)
  \hat{G}_{ik}^{C\top},
\end{align*}
where $\hat{G}_{ik}^{A, s}$ and $\hat{G}_{ik}^{C}$ are evaluated at $\hat{\gamma}$ and $\hat{\alpha}$. Each term is the contribution of interval $k$ under strategy $s$ to $m_i^{Y}$, multiplied by a running sum over the subject's intervals up to and including $k$.

Every block of $\hat{\mathbb{A}}$ and $\hat{\mathbb{B}}$ is therefore a sum of products of quantities available after fitting the three logistic regressions: the fitted probabilities $\hat{\pi}_{ik}$, $\hat{\eta}_{ik}$ and $\hat{\mu}_k^{s}$, the estimated weights $\hat{W}_{ik}^{s}$, and the design vectors $X_{ik}^{A}$, $X_{ik}^{C}$ and $V(k, s)$. The covariance estimate is then $\widehat{\operatorname{Cov}}(\hat{\omega}) = \frac{1}{n} \hat{\mathbb{A}}^{-1} \hat{\mathbb{B}} \hat{\mathbb{A}}^{-\top}$, and $\hat{\Sigma}_\beta$ is its lower-right $q \times q$ block.

Finally, for trimmed weights, $W_{ik}^{s,\tau}(\gamma,\alpha) = \min\left\{\tau, W_{ik}^{s}(\gamma,\alpha)\right\}$, the procedure is unchanged except that each derived weight gradient is multiplied by an indicator that the untrimmed weight is below the trimming threshold. For $\theta \in \{\gamma,\alpha\}$,
\begin{equation*}
  \frac{\partial W_{ik}^{s,\tau}(\gamma,\alpha)}{\partial \theta}
  = I\left\{W_{ik}^{s}(\gamma,\alpha) < \tau\right\}
  \frac{\partial W_{ik}^{s}(\gamma,\alpha)}{\partial \theta}.
\end{equation*}

\section{Delta Method for Cumulative Incidence}\label{app:second}

To keep the confidence interval within an appropriate range of $(0, 1)$ for proportions, the delta method is applied to the cumulative incidence on the complementary log-log scale of $F_K^s$ (equivalently, the log-minus-log of the survival probability $1 - F_K^s$). Define the scalar
\begin{equation*}
  \theta_K^{s}(\beta)
  = \log\left[ -\log\left\{ 1 - F_K^{s}(\beta) \right\} \right]
  = \log\left[ -\sum_{k=1}^{K} \log\left\{ 1 - \mu_k^{s}(\beta) \right\}
  \right].
\end{equation*}
Since $\partial \{ -\log(1 - \mu_k^{s}(\beta)) \} / \partial \beta = \mu_k^{s}(\beta) V(k, s)$, its $q \times 1$ gradient evaluated at $\hat{\beta}$ is
\begin{equation*}
  \hat{\nabla}_{\theta}^{s} =
  \left. \frac{\partial \theta_K^{s}(\beta)}{\partial \beta}
  \right|_{\beta = \hat{\beta}}
  = \frac{\sum_{k=1}^{K} \mu_k^{s}(\hat{\beta}) V(k, s)}
  {-\sum_{k=1}^{K} \log\left\{ 1 - \mu_k^{s}(\hat{\beta}) \right\}},
\end{equation*}
where $\mu_k^{s}(\beta) = \operatorname{expit}\{V(k, s)^\top \beta\}$ is the MSM~\eqref{eq:mu2}. The delta-method variance estimate of $\hat{\theta}_K^{s}$ is $\widehat{\operatorname{Var}}(\hat{\theta}_K^{s}) = \hat{\nabla}_{\theta}^{s\top} \hat{\Sigma}_\beta \hat{\nabla}_{\theta}^{s}$. A $100(1 - a)\%$ confidence interval for $\theta_K^{s}$ is $\hat{\theta}_K^{s} \pm z_{1 - a/2} \, \widehat{\operatorname{Var}}(\hat{\theta}_K^{s})^{1/2}$. Since $F = 1 - \exp\{-\exp(\theta)\}$ is increasing in $\theta$, the interval for $F_K^{s}$ is
\begin{equation*}
  1 - \exp\left[ -\exp\left\{ \hat{\theta}_K^{s}
  \pm z_{1 - a/2} \,
  \widehat{\operatorname{Var}}(\hat{\theta}_K^{s})^{1/2} \right\}
  \right],
\end{equation*}
with the minus sign giving the lower endpoint and the plus sign the upper endpoint.

Unlike $F_K^{s}$, the contrast $\Psi = F_K^1 - F_K^0$ can take either sign, so its interval is formed on the original scale, which should be okay if the estimate is away from the bounds of $[-1,1]$. A $100(1 - a)\%$ Wald confidence interval for $\Psi$ is
\begin{equation*}
  \hat{\Psi} \pm z_{1 - a/2} \,
  \widehat{\operatorname{Var}}(\hat{\Psi})^{1/2}.
\end{equation*}
The delta-method variance estimate is
\begin{equation*}
  \widehat{\operatorname{Var}}(\hat{\Psi}) =
  \hat{\nabla}_{\Psi}^{\top} \hat{\Sigma}_\beta \hat{\nabla}_{\Psi},
\end{equation*}
where $\hat{\nabla}_{\Psi}$ is the $q \times 1$ gradient of $\Psi(\beta) = F_K^1(\beta) - F_K^0(\beta)$ evaluated at $\hat{\beta}$. Because both terms are functions of the same $\hat{\beta}$, the gradient is the difference of the two gradients, and using it with the full $\hat{\Sigma}_\beta$ accounts for the correlation between $\hat{F}_K^1$ and $\hat{F}_K^0$:
\begin{equation*}
  \hat{\nabla}_{\Psi} = \hat{\nabla}_{F}^{1} - \hat{\nabla}_{F}^{0},
  \qquad
  \hat{\nabla}_{F}^{s} =
  \left. \frac{\partial F_K^{s}(\beta)}{\partial \beta}
  \right|_{\beta = \hat{\beta}}
  = \left( 1 - \hat{F}_K^{s} \right)
  \sum_{k=1}^{K} \mu_k^{s}(\hat{\beta}) V(k, s).
\end{equation*}
This follows from $F_K^{s}(\beta) = 1 - \exp\left[ \sum_{k=1}^{K} \log\left\{ 1 - \mu_k^{s}(\beta) \right\} \right]$ and the derivative of $-\log\{1 - \mu_k^{s}(\beta)\}$ given above. Because $\hat{\Sigma}_\beta$ is obtained from the sandwich estimator of Section~\ref{sec:sandwich}, and the gradient has a closed form in terms of the fitted MSM, $\mu_k^{s}(\hat{\beta})$, and the design vectors $V(k, s)$, the interval is readily computable in software without refitting any models.

\section{Accommodating Outcomes Precluded by Competing
Risks}\label{app:competing}

Suppose now that the outcome of interest is a non-terminal event (e.g., hip fracture) and that the terminal event $Y_{ik}$ (e.g., death) is a competing event. The discussion in the main text can be extended to estimate a ``total effect'' using ideas from \citet{Young2020CausalFramework}, which we will not outline. Let $Z_{ik} \in \{0, 1\}$ indicate whether subject $i$ has experienced the non-terminal event by interval $k$, with $Z_{i0} = 0$, and let $Z^s_k$ denote the corresponding potential outcome under strategy $s$. Within each interval, we take $Z_{ik}$ to be determined before $Y_{ik}$: if
both are observed in the same interval, the non-terminal event necessarily occurred before the terminal one. By $Y$ being a competing event we mean that its occurrence precludes subsequent occurrence of $Z$. Formally, the discrete-time hazard among those who are dead is exactly zero at all levels of the conditioning set:
\begin{equation*}
  P\left( Z_k = 1 \mid Y_{k-1} = 1, Z_{k-1} = 0 \right) = 0,
  \qquad k = 1, 2, \dots, K.
\end{equation*}
Since $Y_k$ is monotone, conditioning on $Y_{k-1} = 1$ covers occurrences of $Y$ in all intervals before $k$.

The target estimand is now the cumulative incidence of the non-terminal event by the end of follow-up, $F^{Z,s}_K = P(Z^s_K = 1)$, and the contrast $\Psi^Z = F^{Z,1}_K - F^{Z,0}_K$. Because subjects who experience $Y$ can no longer experience $Z$, this quantity averages over the trajectories of the competing event rather than eliminating it.

The outcome model~\eqref{eq:mu2} is now a model for the discrete-time cause-specific hazard of the competing event, and we add an analogous model for the discrete-time cause-specific hazard of the non-terminal event,
\begin{align*}
  \mu^s_k(\beta) &= P\left( Y^s_k = 1 \mid Y^s_{k-1} = 0, Z^s_k = 0;
  \beta \right) = \operatorname{expit}\left( V(k, s)^\top \beta \right), \\
  \mu^{Z,s}_k(\lambda) &= P\left( Z^s_k = 1 \mid Y^s_{k-1} = 0, Z^s_{k-1} = 0;
  \lambda \right) = \operatorname{expit}\left( H(k, s)^\top \lambda \right),
\end{align*}
where $H(k, s)$ is an $r \times 1$ design vector formed from $k$ and $s$, analogous to $V(k, s)$, and $\lambda$ is the corresponding $r \times 1$ vector of parameters. The cumulative incidence is then
\begin{equation*}
  F^{Z,s}_K = \sum_{k=1}^{K} \mu^{Z,s}_k(\lambda)
  \prod_{j=1}^{k-1} \left\{ 1 - \mu^s_j(\beta) \right\}
  \left\{ 1 - \mu^{Z,s}_j(\lambda) \right\}.
\end{equation*}
Each term is the probability of being free of both events through interval $k-1$ and then experiencing $Z$ in interval $k$.

The two models are fit to the same clone-censor weighted person-time, using the weights $W^s_{ik}(\gamma, \alpha)$ of~\eqref{eq:W3}, by solving $\sum_{i=1}^{n} m^Y_i(\beta, \gamma, \alpha) = 0_q$ and $\sum_{i=1}^{n} m^Z_i(\lambda, \gamma, \alpha) = 0_r$, where
\begin{align*}
  m^Y_i(\beta, \gamma, \alpha) &= \sum_{s \in \{0, 1\}} \sum_{k=1}^{K}
  \left( 1 - Y_{i,k-1} \right) \left( 1 - Z_{ik} \right)
  W^s_{ik}(\gamma, \alpha) \, V(k, s)
  \left\{ Y_{ik} - \mu^s_k(\beta) \right\}, \\
  m^Z_i(\lambda, \gamma, \alpha) &= \sum_{s \in \{0, 1\}} \sum_{k=1}^{K}
  \left( 1 - Y_{i,k-1} \right) \left( 1 - Z_{i,k-1} \right)
  W^s_{ik}(\gamma, \alpha) \, H(k, s)
  \left\{ Z_{ik} - \mu^{Z,s}_k(\lambda) \right\}.
\end{align*}
The estimate $\hat F^{Z,s}_K$ is obtained by plugging $\mu^s_k(\hat\beta)$ and $\mu^{Z,s}_k(\hat\lambda)$ into the expression above.

Finally, because subjects contribute person-time only until the first of the non-terminal event, the competing event, natural censoring, or deviation from the strategy, all at-risk indicators and nuisance hazards must additionally condition on not having experienced the non-terminal event. The at-risk indicators become $R^A_{ik} = (1 - A_{i,k-1})(1 - C_{i,k-1})(1 - Y_{i,k-1})(1 - Z_{i,k-1})$ and $R^C_{ik} = (1 - C_{i,k-1})(1 - Y_{i,k-1})(1 - Z_{i,k-1})$, and the treatment initiation and censoring hazards, $\pi_k(\gamma)$ and~$\eta_k(\alpha)$, additionally condition on $Z_{k-1} = 0$, while the hazard of the competing event above conditions on $Z_k = 0$. Note that the competing event is not a form of censoring: $\eta_k(\alpha)$ continues to model only natural censoring (loss to follow-up). Subjects who experience $Y$ leave the risk set, but through the expression for $F^{Z,s}_K$ above they count as never experiencing $Z$, rather than being treated as censored.

In order to compute the stacked sandwich estimator, we simply add the $r\times 1$ parameter vector $\lambda$ to the full set of parameters as in the main text, $\omega = ( \gamma^\top, \alpha^\top, \beta^\top, \lambda^\top)^\top$. Similarly, the stacked estimating function contribution of subject $i$ defined in the main text, $\psi_i(\omega)$, now additionally includes  $m^Z_i(\lambda, \gamma, \alpha)$:

\begin{equation*}
  \psi_i(\omega) =
  \begin{pmatrix}
    m_i^{A}(\gamma)^\top, &  
    m_i^{C}(\alpha)^\top, & 
    m_i^{Y}(\beta, \gamma, \alpha)^\top, & 
    m^Z_i(\lambda, \gamma, \alpha)^\top
  \end{pmatrix}^\top.
\end{equation*}

The bread and meat of the stacked sandwich estimator are created from this new stacked function $ \psi_i(\omega)$. Additional partial derivatives of $ m^Z_i(\lambda, \gamma, \alpha)$, analogous to those in Appendix \ref{app:first}, will be required in the bread. Similarly, additional differentiation, analogous to Appendix \ref{app:second}, will be required for the subsequent delta method. Since $ m^Z_i(\lambda, \gamma, \alpha)$ corresponds to just another logistic regression, the derivatives will work out similarly even if tedious to carry out.

\end{document}